\pdfoutput=1
\documentclass[journal]{IEEEtran}

\usepackage[flushleft]{threeparttable}
\usepackage{amsmath,amsfonts,amssymb}
\usepackage{mathtools}
\usepackage{cite}
\usepackage{array}
\usepackage[caption=false,font=normalsize,labelfont=sf,textfont=sf]{subfig}

\usepackage{dblfloatfix}
\usepackage{etoolbox}
\usepackage{booktabs}

\usepackage[]{footmisc}
\usepackage{textcomp}
\usepackage{enumitem}
\usepackage{url}
\usepackage{verbatim}
\usepackage{graphicx}
\usepackage{multirow}
\usepackage{multicol}
\usepackage{colortbl,xcolor}
\usepackage{tikz}

\usepackage{dashbox}%
\usepackage{algorithm}

\begin{document}
\bstctlcite{IEEEexample:BSTcontrol}
\title{VORTEX: VLSI Architectures for Efficient FPGA Realization of Optimized DPD Recurrent Units}
\author{Xiaodong~Liu, Anees~Rehman, Mohd~Tasleem~Khan,~\IEEEmembership{Senior~Member,~IEEE},
        Yuan~Ding,~\IEEEmembership{Member,~IEEE}, George~Goussetis,~\IEEEmembership{Fellow,~IEEE},
        Haijun~Fan,~\IEEEmembership{Member,~IEEE}, Souheil~Ben~Smida,~\IEEEmembership{Member,~IEEE},
        and~João~F.~C.~Mota,~\IEEEmembership{Member,~IEEE}%
\thanks{Xiaodong Liu and Anees Rehman contributed equally to this work.}
\thanks{This work was supported in part by the MSCA Industrial Doctorate Program HARMONY: Innovating New Space Frontiers: Harmonised Federated and Fractionated Systems Unlocking Fresh Perspectives for Satellite Services, funded by the European Union's Horizon Europe Research and Innovation Program under Grant Agreement N$^\circ$101072798; and in part by the UK Engineering and Physical Sciences Research Council (EPSRC) under Grant EP/Y037197/1.}
\thanks{Xiaodong Liu is with the Chinese University of Hong Kong, Hong Kong. The remaining authors are with the Institute of Sensors, Signals and Systems, School of Engineering and Physical Sciences, Heriot-Watt University, Edinburgh EH14~4AS, U.K.}
}
\maketitle

\begin{abstract}
Power amplifiers (PAs) must run near saturation to be power-efficient, but this causes nonlinear distortion that degrades signal quality and leaks energy into adjacent channels. Digital predistortion (DPD) compensates for it, yet neural network-based DPD on resource-constrained hardware must balance linearization performance against computational cost. To meet this requirement, this paper presents the VORTEX framework, which maps two optimized recurrent units for DPD, the modulated recurrent unit (MRU) and the circulant recurrent unit (CRU), onto fixed-point VLSI architectures for efficient implementation. Both units operate on phase-normalized inputs and hidden states augmented with real-valued envelope states. The MRU uses a dynamic sigmoid gate for input-adaptive update modulation together with a lightweight static memory component. The CRU replaces the dense input projection with a block-circulant parametrization followed by a dense output stage, substantially reducing the parameter count while preserving structured linear mixing. The CRU-R refactors the block-circulant stage of the CRU to reduce its multiplications; it starts from the trained CRU and is fine-tuned separately in fixed point. In fixed point, the MRU outperforms existing DPD units at longer word lengths, while the CRU trades some accuracy for a quarter of the parameters. The FPGA implementation on the AMD RFSoC 4x2 board sustains 611.9~MSa/s at 320~MHz.
\end{abstract}


\section{Introduction}
\IEEEPARstart{M}{odern} wireless transmitters demand efficient and linear radio-frequency transmission, yet these two requirements are fundamentally in tension at the power amplifier (PA)~\cite{khan2026}. Operating the PA at its most power-efficient point inevitably drives it into a nonlinear regime, introducing distortions that degrade signal quality and violate spectral emission regulations~\cite{guan2014}. This challenge is particularly acute in power-constrained platforms such as satellite payloads and dense antenna arrays~\cite{hou2026modelling}.

Digital predistortion (DPD) remains the prevailing approach for PA linearization, compensating nonlinear dynamic distortion in the digital domain before the PA~\cite{guan2014,gilabert2020}. Classical model-based methods, including generalized memory polynomials (GMPs)~\cite{guan2014,gilabert2020,morgan2006} and dynamic deviation reduction (DDR)~\cite{zhu2006} structures, are well studied, interpretable, and easy to implement. However, their computational complexity grows rapidly with nonlinear order, memory depth, and signal bandwidth, creating a fundamental tension between fidelity and deployability~\cite{guan2014,wu2024opendpd}. Resolving this in real time at wideband sample rates demands a platform that combines algorithmic flexibility with energy-efficient parallel computation, a role for which field-programmable gate arrays (FPGAs) are well suited~\cite{chen2025comet, antunes2025fpga}.

Neural network (NN)-based DPD has emerged as a flexible alternative with stronger representational capacity, using time-delay~\cite{mkadem2011,gotthans2014,wang2019,zhang2019}, feedforward~\cite{hongyo2019}, convolutional~\cite{hu2022}, and residual~\cite{wu2020} architectures. However, most of these represent memory through explicit delayed input samples, so parameter count and multiplier cost grow with memory length~\cite{gotthans2014,wang2019,zhang2019}. Recurrent NNs (RNNs) suit DPD well because the hidden state provides temporal memory that aligns naturally with PA dynamics, reducing the need for tap-heavy feedforward processing. Gated variants such as long short-term memory (LSTM) and gated recurrent unit (GRU) networks mitigate the vanishing and exploding gradients of unfolded networks~\cite{hochreiter1997long,nosouhian2021review}. A persistent limitation of recurrent DPD, however, is the handling of the complex baseband signal phase~\cite{kobal2022a,kobal2022b,fischer2023,fischer2024a}.

Real-valued NNs process the $I$ and $Q$ components of the complex-valued input independently, allowing the network to learn responses that vary with absolute input phase, even though PA distortion at passband is physically phase-independent. This possibility of violating physics slows down convergence and degrades the complexity--accuracy trade-off. Phase normalization~\cite{fischer2023phase} addresses this via per-sample derotation of the input and output, but extending it to stateful RNNs is non-trivial: the hidden state carries phase-referenced memory and must be consistently co-rotated at every sample boundary. Moreover, a substantial component of PA nonlinearity is governed by the signal envelope independently of phase, which a purely $I/Q$-structured hidden state does not explicitly capture~\cite{wang2019}. Augmenting the recurrent state with real-valued envelope states, which are exempt from phase renormalization, addresses this gap at little extra cost~\cite{van2018unreasonable,fischer2025}.

 Two quantities govern the FPGA resource cost of a recurrent DPD unit: the parameter count, which sets the number of weights to store or hardwire, and the number of multiply-accumulate (MAC) operations per sample, which sets the multipliers needed to sustain one sample per clock cycle. Together they decide whether a unit fits a given device at the required sample rate. For dense recurrent units, both grow quadratically with the hidden dimension, which is hard to sustain at full sample rate under tight silicon budgets. JANET~\cite{van2018unreasonable} and the Residual Recurrent Unit (RRU)~\cite{fischer2025,zakovskis2021} each fall short: JANET adapts its update to the input but needs dense gate and candidate projections, while the RRU is cheaper but gates statically, and its dense projection still grows quadratically.

A practical deployment gap nonetheless remains: existing recurrent DPD studies focus on linearization accuracy, while hardware-aware efforts rely on mixed-precision arithmetic, pruning, or general accelerator efficiency~\cite{wu2024,li2025}. Circulant matrices \cite{gray2006toeplitz} have proved effective in speech recognition~\cite{yalamarthy2019low,khan2022architectural,alhartomi2023low} and FPGA deployment~\cite{li2018}, yet remain unexplored in gated recurrent DPD~\cite{khan2026}. Unlike quantization, which leaves weight and multiplication counts unchanged, or pruning, which adds irregular indexing, they compress by construction, with shared weights, regular dataflow, and a convolutional structure permitting arithmetic sharing. To the best of our knowledge, no prior work has jointly examined gate design and structured compression across linearization performance, fixed-point robustness, and FPGA cost.

Motivated by this gap, this paper introduces VORTEX, a framework for the efficient FPGA realization of recurrent DPD. It combines envelope-augmented phase normalization with two recurrent units: the modulated recurrent unit (MRU), which decouples an input-adaptive update gate from retention at the computational cost of JANET, and the circulant recurrent unit (CRU), which reduces the parameter count and the number of arithmetic operations per sample (FLOPs, with one MAC counted as two) through structured linear mixing. Linearization is assessed by the normalized mean square error (NMSE) for in-band modeling accuracy, the error vector magnitude (EVM) for signal integrity at the receiver, and the adjacent channel power ratio (ACPR) for compliance with spectral emission limits. The main contributions of this work are as follows:
\begin{itemize}
\item We propose VORTEX, which combines envelope-augmented phase normalization~\cite{fischer2023phase,fischer2025} and input-end finite-impulse response (FIR) filtering~\cite{zhang2023block} with the proposed RUs in one fixed-point datapath.
\item We introduce the MRU, a recurrent unit with a dynamic sigmoid gate for input-adaptive update modulation and a lightweight static memory component.
\item We introduce the CRU, a recurrent unit with a circulant input projection followed by a dense output stage, which reduces parameters and FLOPs. We further derive the CRU-R, which refactors the circulant stage to reduce multiplications and is fine-tuned separately in fixed point.
\item We present the fixed-point architectures and fixed-point training of both units.
\item We validate the MRU, CRU, and CRU-R on the AMD RFSoC 4x2 FPGA.
\end{itemize}

The remainder of this paper is organized as follows. Section~\ref{dpd-sec} presents the DPD model and its training through a PA model, together with the input embedding, phase normalization, input history, and augmented hidden states. Section~\ref{sec:proposed_cells} introduces the proposed recurrent units. Section~\ref{sec:Fixed_point} describes their fixed-point hardware architectures. Section~\ref{sec:results} reports the computational complexity analysis, training results, and FPGA implementation results. Finally, Section VI concludes the paper.

\section{Digital Predistortion}\label{dpd-sec}
\subsection{Modeling}
\label{sec:formulation}
Let $s_k \in \mathbb{C}$ denote the desired complex baseband transmit
signal, $x_k \in \mathbb{C}$ the predistorted PA input, and
$y_k \in \mathbb{C}$ the measured PA output at discrete-time index $k$. Since a practical PA exhibits both
nonlinear and memory effects, its input--output relation in terms of a
nonlinear dynamic operator $\mathcal{G}(\cdot)$ is represented as
\begin{equation}
  y_k = \mathcal{G}(\mathbf{x}_k),
  \label{eq:pa_model}
\end{equation}
where
\begin{equation}
  \mathbf{x}_k = [x_k,\, x_{k-1},\, x_{k-2},\, \ldots]^{\mathsf{T}}
  \label{eq:pa_vec}
\end{equation}
collects the current and past PA input samples that determine the PA output.

To compensate for the PA's nonlinear distortion, a DPD unit
is placed before the PA so that the cascade behaves approximately linearly
over the signal bandwidth of interest \cite{khan2026}. The DPD is modeled as a
nonlinear dynamic mapping
\begin{equation}
  x_k = \mathcal{P}_{\boldsymbol{\theta}}(\mathbf{s}_k),
  \label{eq:predistorter}
\end{equation}
where
$\mathbf{s}_k = [s_k,\, s_{k-1},\, \ldots,\, s_{k-M}]^{\mathsf{T}}
\in \mathbb{C}^{M+1}$ is the DPD input vector, $M$ is the
DPD memory depth, and $\boldsymbol{\theta}$ denotes the trainable
model parameters. The DPD objective is to make the overall cascade
approximately linear,
\begin{equation}
  y_k = \mathcal{G}\!\left(\mathcal{P}_{\boldsymbol{\theta}}(\mathbf{s}_k)
  \right) \approx G\, s_k,
  \label{eq:dpd_goal}
\end{equation}
where $G \in \mathbb{C}$ is the linear gain of the PA.

The DPD is identified with the direct learning architecture through a differentiable behavioral model of the PA~\cite{wu2024opendpd}. A model $\hat{\mathcal{G}}_{\boldsymbol{\phi}}(\cdot)$, here a GRU with 23 hidden units, is first fitted to the measured PA input--output data,
\begin{equation}
  \boldsymbol{\phi}^{\star} \in \arg\min_{\boldsymbol{\phi}}
  \frac{1}{K}\sum\nolimits_{k=1}^{K}
  \bigl| y_k - \hat{\mathcal{G}}_{\boldsymbol{\phi}}(\mathbf{x}_k) \bigr|^2,
  \label{eq:pa_fit}
\end{equation}
where $K$ is the number of training samples. The fitted model is then frozen, and the linear gain of the PA is estimated from the same data as
\begin{equation}
  G = \frac{\sum_{k} y_k x_k^{*}}{\sum_{k} |x_k|^2} \in \mathbb{C}.
  \label{eq:gain_est}
\end{equation}
The DPD parameters are then trained through the cascade, so that the gain-normalized output of the PA model reproduces the DPD input:
\begin{equation}
  \boldsymbol{\theta}^{\star} \in \arg\min_{\boldsymbol{\theta}}
  \frac{1}{K}\sum\nolimits_{k=1}^{K}
  \Bigl| s_k - \tfrac{1}{G}\,\hat{\mathcal{G}}_{\boldsymbol{\phi}^{\star}}\!\bigl(\mathcal{P}_{\boldsymbol{\theta}}(\mathbf{s}_k)\bigr) \Bigr|^2 .
  \label{eq:loss}
\end{equation}
Because the PA model is differentiable, the gradient of~\eqref{eq:loss} passes through it to $\boldsymbol{\theta}$. At inference, $\mathcal{P}_{\boldsymbol{\theta}^{\star}}$ operates on $\mathbf{s}_k$ as in~\eqref{eq:predistorter}.

\subsection{Real-Valued Input Embedding}
\label{sec:embedding}
 
Let $\xi_k \in \mathbb{C}$ denote the complex-valued driving signal of the
recurrent model. For PA modeling, $\xi_k = x_k$; for the DPD, $\xi_k = s_k$. Writing $\xi_k$ in in-phase and
quadrature components as $\xi_k = \xi_{I,k} + j\,\xi_{Q,k}$, its
instantaneous envelope is
\begin{equation}
  e_k = |\xi_k| = \sqrt{\xi_{I,k}^2 + \xi_{Q,k}^2}.
  \label{eq:envelope}
\end{equation}
The real-valued input embedding is then defined as
\begin{equation}
  \mathbf{u}_k  = \bigl[\xi_{I,k},\;\xi_{Q,k},\;e_k,\;e_k^3,\;\ldots,\;e_k^{2R-1}
  \bigr]^{\mathsf{T}} \in \mathbb{R}^{2+R},
  \label{eq:embedding}
\end{equation}
where $R$
determines the highest odd-order envelope term. In the configuration evaluated in this work, the RU input consists only of the phase-normalized $I/Q$ samples of Section~\ref{sec:input_history}, while the envelope is captured by the envelope states of Section~\ref{sec:aug_states}.

\subsection{Phase Normalization}
\label{sec:phase_norm}

PA distortions originate at the passband and are therefore independent of the absolute phase of the complex baseband signal $\xi_k = |\xi_k|e^{j\varphi_k}$. Formally, a constant phase offset $\psi$ at the amplifier input passes through unchanged, so the distortion operator $\mathcal{G}(\cdot)$ introduced in~\eqref{eq:pa_model} must satisfy
\begin{equation}
    \mathcal{G}\!\left(\mathbf{x}_k\, e^{j\psi}\right)
    = e^{j\psi}\, \mathcal{G}\!\left(\mathbf{x}_k\right),
    \label{eq:phase_equiv}
\end{equation}
where $\mathbf{x}_k\, e^{j\psi}$ denotes element-wise multiplication of every entry of $\mathbf{x}_k$ in~\eqref{eq:pa_vec} by the common phase factor $e^{j\psi}$.

A real-valued NN processing the $I$ and $Q$ components separately does not inherently satisfy~\eqref{eq:phase_equiv}, treating each input phase angle as a distinct condition and inflating the dimensionality of the learned mapping. Phase normalization corrects this via the per-sample derotation factor
\begin{equation}
    \rho_k = {\xi_k^{*}}/{|\xi_k|} = e^{-j\varphi_k},
    \label{eq:derotation}
\end{equation}
which rotates the current sample onto the positive real axis, concentrating the effective input distribution seen by the network around a single phase reference.

The recurrent unit (RU) used for DPD is stateful: at each sample $k$, it maps the current input and the previous hidden state $\mathbf{H}_{k-1} \in \mathbb{C}^{1 \times N_{\textnormal{IQ}}}$, consisting of $N_{\textnormal{IQ}}$ complex $I/Q$ states, to the output $y_k$ and the updated state $\mathbf{H}_k$, as detailed in Section~\ref{sec:proposed_cells}. Derotating only the input and output is therefore insufficient. The hidden state is referenced to the phase frame of sample $k{-}1$; passing it unmodified to step $k$ introduces a spurious inter-sample offset $\Delta\varphi_k = \varphi_k - \varphi_{k-1}$, corrupting accumulated phase memory. The state must be co-rotated by $\rho_k$ at every step, giving the phase-normalized recurrent update
\begin{equation}
    \bigl[\rho_k y_k,\;\rho_k \mathbf{H}_k\bigr]
    = f_{\textnormal{RU}}\!\left(\hat{X}_k,\;\rho_k \mathbf{H}_{k-1}\right),
    \label{eq:pn_rnn}
\end{equation}
where $\hat{X}_k$ is the phase-normalized RU input defined in Section~\ref{sec:input_history}, and $f_{\textnormal{RU}}(\cdot)$ denotes the state-update function of the recurrent unit. The effective hidden-state rotation at each step is $\rho_k \rho_{k-1}^{*} = e^{-j\Delta\varphi_k}$, which preserves relative phase information while removing the absolute offset.

\subsection{Incorporating Signal History at the RU Input}
\label{sec:input_history}

\begin{figure}[!t]
  \centering
  \includegraphics[width=0.89\columnwidth]{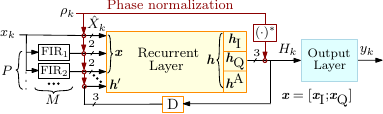}
  \caption{Phase-normalized RU with augmented hidden states. The derotation factor $\rho_k$ is applied to the inputs and the fed-back hidden state (brown path). The hidden state is partitioned into $I/Q$ states ($\mathbf{h}_{\textnormal{I}}, \mathbf{h}_{\textnormal{Q}}$) and envelope states ($\mathbf{h}^{\textnormal{A}}$), and the phase is restored by multiplication with $\rho_k^{*}$ at the output.}
  \label{fig:phase_norm_rnn}
\end{figure}

Although the recurrent state implicitly retains past information, recent samples tend to dominate instantaneous PA distortion. Supplying them as explicit inputs relieves pressure on the recurrent 
pathway and improves the complexity--accuracy trade-off. Two complementary strategies are considered, both illustrated in Fig.~\ref{fig:phase_norm_rnn}. On one hand, \textit{direct memory inputs} append the $M$ most recent samples 
to the current input, forming
\begin{equation}
    \mathbf{X}^{M}_{k} = \bigl[\xi_k,\;\xi_{k-1},\;\ldots,\;
                                 \xi_{k-M}\bigr].
    \label{eq:direct_memory}
\end{equation}
\noindent On the other hand, \textit{input-end FIR filtering} instead condenses a longer history 
through a bank of $P$ parallel FIR filters, with a residual bypass 
retaining the unfiltered current sample:
\begin{equation}
    \mathbf{X}^{F}_{k} = \bigl[\xi_k,\;
                                 \mathbf{X}^{M}_{k}\,\mathbf{W}_{F}\bigr],
    \label{eq:fir_input}
\end{equation}
where $\mathbf{W}_{F} \in \mathbb{C}^{(M+1)\times P}$ are filter 
coefficients trained jointly with the network. The filters adapt 
freely during training and converge to frequency-selective responses 
that reflect the spectral structure of the PA memory~\cite{zhang2023block}.

In either case, the full history vector is brought into the 
normalized phase frame of Section~\ref{sec:phase_norm} by applying 
$\rho_k$ element-wise:
\begin{equation}
    \hat{\mathbf{X}}^{(\cdot)}_{k} = \rho_k\,\mathbf{X}^{(\cdot)}_{k},
    \label{eq:norm_inputs}
\end{equation}
which preserves all relative inter-sample phase differences. Stacking the real and imaginary parts of the resulting vector gives the real RU input $\hat{X}_k \in \mathbb{R}^{1 \times N_{\textnormal{in}}}$ used in~\eqref{eq:pn_rnn} and its augmented counterpart below.

\subsection{Augmented Hidden States}
\label{sec:aug_states}

A significant portion of PA nonlinearity depends primarily on the 
signal envelope rather than its phase trajectory. Encoding all 
hidden states as complex $I/Q$ quantities, as in~\eqref{eq:pn_rnn}, 
does not explicitly accommodate this behavior. The hidden state is 
therefore partitioned into two complementary groups: complex-valued $I/Q$ states $\mathbf{H}_k \in \mathbb{C}^{1 \times N_{\textnormal{IQ}}}$, which
undergo phase renormalization at every step, and auxiliary 
real-valued envelope states $\mathbf{H}^{\textnormal{A}}_k \in 
\mathbb{R}^{1 \times N_{\textnormal{A}}}$, exempt from renormalization 
so that they accumulate amplitude information without phase 
interference. The augmented update extending~\eqref{eq:pn_rnn} is
\begin{equation}
    \bigl[\rho_k y_k,\;\rho_k \mathbf{H}_k,\;
          \mathbf{H}^{\textnormal{A}}_k\bigr]
    = f_{\textnormal{RU}}\!\left(\hat{X}_k,\;
          \rho_k \mathbf{H}_{k-1},\;
          \mathbf{H}^{\textnormal{A}}_{k-1}\right).
    \label{eq:pn_rnn_aug}
\end{equation}

Internally, both groups are concatenated into a single real-valued 
vector processed uniformly by the recurrent unit:
\begin{equation}
    \mathbf{h}^{(\cdot)}
    = \Bigl[\mathbf{h}^{(\cdot)}_{\textnormal{I}},\;
             \mathbf{h}^{(\cdot)}_{\textnormal{Q}},\;
             \mathbf{h}^{(\cdot)}_{\textnormal{A}}\Bigr]
        \in \mathbb{R}^{1 \times (2N_{\textnormal{IQ}} + N_{\textnormal{A}})},
    \label{eq:state_partition}
\end{equation}
where $(\cdot)$ denotes either the incoming ($'$) or outgoing state. 
The boundary mappings between the external complex representation 
and the internal real partition are
\begin{alignat}{2}
    \mathbf{h}'_{\textnormal{I}} + j\mathbf{h}'_{\textnormal{Q}}
        &= \rho_k \mathbf{H}_{k-1}, \quad
     &\mathbf{h}'_{\textnormal{A}} &= \mathbf{H}^{\textnormal{A}}_{k-1},
    \label{eq:boundary_in}\\[3pt]
    \mathbf{H}_k
        &= \rho_k^{*}
           \bigl(\mathbf{h}_{\textnormal{I}}+j\mathbf{h}_{\textnormal{Q}}\bigr),
     \quad
     &\mathbf{H}^{\textnormal{A}}_k &= \mathbf{h}_{\textnormal{A}}.
    \label{eq:boundary_out}
\end{alignat}
The $I/Q$ states are thus anchored to a consistent phase reference 
at every sample boundary, while the envelope states pass through 
unchanged, providing dedicated amplitude-domain memory. Together, 
the two groups equip the RU to handle both 
phase-sensitive and envelope-dominated PA nonlinearities within a 
single unified real-valued architecture, as illustrated in 
Fig.~\ref{fig:phase_norm_rnn}.

The output is obtained from the de-rotated $I/Q$ state by a complex-valued linear output layer,
\begin{equation}
    y_k = \mathbf{H}_k\,\mathbf{c}_o,
    \label{eq:output_layer}
\end{equation}
where $\mathbf{c}_o \in \mathbb{C}^{N_{\textnormal{IQ}} \times 1}$ is trainable. Since $\mathbf{H}_k$ is referenced to the absolute phase frame by~\eqref{eq:boundary_out}, $y_k$ needs no further phase restoration, consistent with~\eqref{eq:pn_rnn_aug}.

\begin{table}[!t]
\centering
\begin{threeparttable}
\caption{Definitions of $\boldsymbol{\alpha}_k$ and $\boldsymbol{\beta}_k$ for existing RUs}
\label{tab:cell_gating}
\setlength{\tabcolsep}{6pt}
\renewcommand{\arraystretch}{1.3}

\begin{tabular}{lccc}
\toprule
\textbf{Unit}
    & $\boldsymbol{\alpha}_k$
    & $\boldsymbol{\beta}_k$
    & \textbf{Input-adaptive} \\
\midrule
JANET~\cite{van2018unreasonable}
    & $\sigma(\tilde{\mathbf{u}}_k W_f + \mathbf{b}_f)$
    & $\mathbf{1} - \boldsymbol{\alpha}_k$
    & Yes \\
RRU/Deep-RRU~\cite{fischer2025}
    & $\sigma(C)$
    & $Z$
    & No \\
\bottomrule
\end{tabular}

\begin{tablenotes}
\item $\sigma(\cdot)$ denotes the sigmoid function; $W_f$ and $\mathbf{b}_f$ are trainable gate parameters; $C \in \mathbb{R}$ is a learned scalar shared across all hidden units; and $Z \in \mathbb{R}^{1 \times N}$ is a learned ReZero vector. A scalar gate is broadcast to every hidden dimension. Deep-RRU differs from RRU only in the candidate update.
\end{tablenotes}

\end{threeparttable}
\end{table}

\section{Proposed Gated Recurrent Units}
\label{sec:proposed_cells}

For notational compactness, the total real hidden-state dimension
is defined as $N \triangleq 2N_{\textnormal{IQ}} + N_{\textnormal{A}}$,
absorbing the envelope states into a single index. The combined
internal state $\mathbf{h}'_k = [\mathbf{h}'_{\textnormal{I}},\,
\mathbf{h}'_{\textnormal{Q}},\,\mathbf{h}'_{\textnormal{A}}] \in
\mathbb{R}^{1 \times N}$ is defined in~\eqref{eq:state_partition},
and the concatenated RU input is
\begin{equation}
    \tilde{\mathbf{u}}_k = \bigl[\hat{X}_k,\;\mathbf{h}'_k\bigr]
    \in \mathbb{R}^{1 \times (N_{\textnormal{in}}+N)},
    \label{eq:concat_aug}
\end{equation}
where $\hat{X}_k \in \mathbb{R}^{1 \times N_{\textnormal{in}}}$ is the 
phase-normalized feature vector from~\eqref{eq:norm_inputs}.

The RUs examined in this work share a common state-transition structure. Given the row vector $\tilde{\mathbf{u}}_k \in \mathbb{R}^{1 \times (N_{\textnormal{in}}+N)}$ from~\eqref{eq:concat_aug} and the candidate update $\mathbf{v}_k = \tanh\!\left(\tilde{\mathbf{u}}_k W_v + \mathbf{b}_v\right) \in \mathbb{R}^{1 \times N}$, with weight matrix $W_v \in \mathbb{R}^{(N_{\textnormal{in}}+N)\times N}$ and bias $\mathbf{b}_v \in \mathbb{R}^{1 \times N}$, the hidden state evolves as
\begin{equation}
    \mathbf{h}_k = \boldsymbol{\alpha}_k \odot \mathbf{h}'_k
                 + \boldsymbol{\beta}_k \odot \mathbf{v}_k,
    \label{eq:unified}
\end{equation}
where $\mathbf{h}'_k$ is the incoming state after co-rotation in~\eqref{eq:boundary_in}, $\boldsymbol{\alpha}_k$ and $\boldsymbol{\beta}_k$ are the retention and update signals, respectively, and $\odot$ denotes the elementwise product. Each signal is either a vector in $\mathbb{R}^{1 \times N}$ or a scalar broadcast to all hidden dimensions. The existing RUs, i.e., JANET~\cite{van2018unreasonable} and RRU/Deep-RRU~\cite{fischer2025}, differ only in the definitions of $\boldsymbol{\alpha}_k$ and $\boldsymbol{\beta}_k$, as listed in Table~\ref{tab:cell_gating}.

JANET sets $\boldsymbol{\alpha}_k = \mathbf{f}_k$ and $\boldsymbol{\beta}_k = \mathbf{1} - \mathbf{f}_k$, where $\mathbf{f}_k = \sigma(\tilde{\mathbf{u}}_k W_f + \mathbf{b}_f)$ is a dynamic forget gate. This is input-adaptive but couples retention and update: any increase in memory retention proportionally suppresses the candidate update, irrespective of how informative the current input is. RRU removes this coupling by using static trainable parameters, $\boldsymbol{\alpha}_k = \sigma(C)$ and $\boldsymbol{\beta}_k = Z$, where $C \in \mathbb{R}$ is a learned scalar shared across all hidden units and $Z \in \mathbb{R}^{1 \times N}$ is a learned ReZero vector. This decouples retention from update and simplifies inference, but forfeits input-adaptive control: the update is weighted identically regardless of the instantaneous signal. Deep-RRU extends RRU with a two-stage $\tanh$ candidate update, increasing nonlinear expressivity while keeping the gating static and input-agnostic.

\begin{figure}[!t]
  \centering
  \includegraphics[width=0.90\columnwidth]{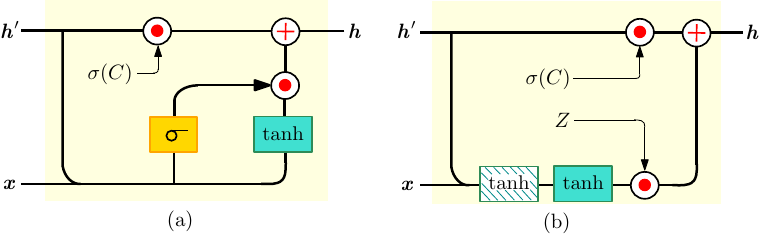}
  \caption{Proposed architecture of the considered RUs: (a)~MRU. (b)~CRU.}
  \label{fig:cells}
\end{figure}

Of these RUs, JANET is input-adaptive but couples retention and update, whereas RRU and Deep-RRU decouple them but are input-agnostic. None therefore offers input-adaptive update modulation independent of retention. This is important in PA modeling, where distortion varies rapidly with instantaneous signal power. The proposed RUs address this gap from complementary directions: the MRU, shown in Fig.~\ref{fig:cells}(a), introduces a decoupled dynamic update gate at the computational cost of JANET, while the CRU, shown in Fig.~\ref{fig:cells}(b), uses a structured circulant input projection to achieve competitive accuracy with fewer parameters.

The MRU keeps the static scalar retention $\boldsymbol{\alpha}_k = \sigma(C)$ of the RRU and sets $\boldsymbol{\beta}_k = \mathbf{g}_k$, a dynamic gate computed from $\tilde{\mathbf{u}}_k$ at each step. Its equations are
\begin{align}
    \mathbf{g}_k &= \sigma\!\left(\tilde{\mathbf{u}}_k W_g + \mathbf{b}_g\right), \label{eq:MRU_gate}\\
    \mathbf{n}_k &= \tanh\!\left(\tilde{\mathbf{u}}_k W_n + \mathbf{b}_n\right), \label{eq:MRU_update}\\
    \mathbf{h}_k &= \sigma(C)\odot\mathbf{h}'_k + \mathbf{g}_k\odot\mathbf{n}_k, \label{eq:MRU_h}
\end{align}
where $W_g, W_n \in \mathbb{R}^{(N_{\textnormal{in}}+N)\times N}$ and $\mathbf{b}_g, \mathbf{b}_n \in \mathbb{R}^{1 \times N}$ are trainable, and $C \in \mathbb{R}$ is a static scalar, so that $\sigma(C) \in (0,1)$.  Unlike JANET, where $\boldsymbol{\beta}_k = \mathbf{1} - \mathbf{f}_k$ ties the update to the retention gate, $\mathbf{g}_k$ and $\sigma(C)$ are computed from separate parameters. The MRU can therefore modulate the update according to the instantaneous signal while the retention level stays fixed.

In any of the RUs above, the dominant parameter cost scales as $\mathcal{O}\!\left((N_{\textnormal{in}}+N)N\right)$, owing to the dense matrix that transforms $\tilde{\mathbf{u}}_k$. The CRU replaces this input projection with a block-circulant parametrization, which within each block is a circular convolution of the input with a learned kernel. A circulant matrix $\boldsymbol{\Phi}(\mathbf{w}) \in \mathbb{R}^{L \times L}$ is fully determined by a generating vector $\mathbf{w} = [w_1, \ldots, w_L]^\top$, each row being a cyclic shift of the previous one,
\begin{equation}
    \boldsymbol{\Phi}(\mathbf{w}) =
    \begin{bmatrix}
        w_1     & w_L     & \cdots & w_2     \\
        w_2     & w_1     & \cdots & w_3     \\
        \vdots  &         & \ddots & \vdots  \\
        w_L     & w_{L-1} & \cdots & w_1
    \end{bmatrix},
    \label{eq:circ_def}
\end{equation}
so it needs only $L$ stored entries instead of $L^2$. The input $\tilde{\mathbf{u}}_k$ is split into $B = \lceil(N_{\textnormal{in}}+N)/L\rceil$ blocks of length $L$, with the last block zero-padded if necessary, and each block $\tilde{\mathbf{u}}_k^{(b)}$ is multiplied by its own circulant matrix $\boldsymbol{\Phi}(\mathbf{w}^{(b)})$. The first-stage candidate is
\begin{equation}
    \boldsymbol{\gamma}_k = \tanh\!\left(
    \tilde{\mathbf{u}}_k
    \begin{bmatrix}
        \boldsymbol{\Phi}(\mathbf{w}^{(1)}),\;
        \cdots,\;
        \boldsymbol{\Phi}(\mathbf{w}^{(B)})
    \end{bmatrix}^{\mathsf{T}}
    + \mathbf{b}_u\right)
    \in \mathbb{R}^{1 \times N_h},
    \label{eq:CRU_v}
\end{equation}
where $N_h = L$ and $\mathbf{b}_u \in \mathbb{R}^{1 \times N_h}$ is a bias. This reduces the parameter count of the stage from $\mathcal{O}\!\left((N_{\textnormal{in}}+N)N_h\right)$ to $\mathcal{O}(BL)$, at the cost of restricting each block to a structured linear map. A dense layer then restores the full hidden dimension,
\begin{equation}
    \mathbf{v}'_k = \tanh\!\left(\boldsymbol{\gamma}_k\,\mathbf{W}_h + \mathbf{b}_h\right) \in \mathbb{R}^{1 \times N},
    \label{eq:CRU_v2}
\end{equation}
with $\mathbf{W}_h \in \mathbb{R}^{N_h \times N}$ and $\mathbf{b}_h \in \mathbb{R}^{1 \times N}$, and the hidden state is updated with static gating,
\begin{equation}
    \mathbf{h}_k = \sigma(C)\odot\mathbf{h}'_k + Z\odot\mathbf{v}'_k,
    \label{eq:CRU_h}
\end{equation}
where $C \in \mathbb{R}$ is a scalar retention parameter with $\sigma(C) \in (0,1)$, and $Z \in \mathbb{R}^{1 \times N}$ is a ReZero vector initialized to zero~\cite{bachlechner2021rezero}. Within the template~\eqref{eq:unified}, the CRU keeps $\boldsymbol{\alpha}_k = \sigma(C)$ and $\boldsymbol{\beta}_k = Z$ of the RRU and changes only the candidate computation: the block-circulant stage compresses the input projection, and the dense stage restores the hidden dimension. This trades part of the accuracy of a dense RU for a much smaller parameter budget, as quantified in Section~\ref{sec:results}.

\begin{figure*}[!t]
  \centering
  \includegraphics[width=0.90\linewidth]{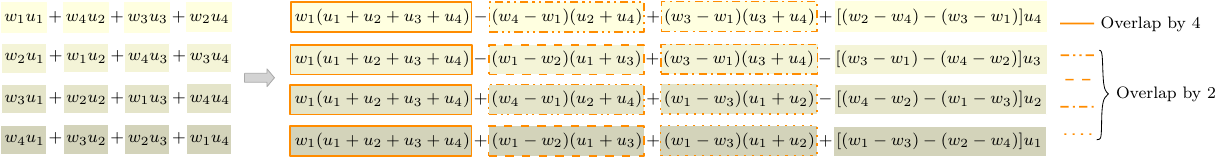}
\caption{Refactorization of the circulant matrix--vector multiplication (MVM) for $L=4$. Left: naive evaluation with $16$ multiplications. Right: factored form, where $w_1 S$ is shared by all rows and each product of a difference coefficient $(w_j - w_1)$ with a sum of two inputs is shared by two rows, reducing the count to $9$.}
  \label{fig5}
\end{figure*}

At inference, the block-circulant stage of the CRU admits a refactorization that reduces the multiplication count, the dominant arithmetic cost on fixed-point hardware. The resulting form, CRU-R, starts from the floating-point CRU model. Because the refactorization is exact only in infinite precision, it is fine-tuned separately in fixed point, as described in Section~\ref{sec:training}. Each output of a block product in~\eqref{eq:CRU_v} is naively evaluated as
\begin{equation}
    \bigl[\tilde{\mathbf{u}}_k^{(b)}\,\boldsymbol{\Phi}(\mathbf{w}^{(b)})^{\mathsf{T}}\bigr]_i =
    \sum\nolimits_{j=1}^{L} w^{(b)}_{((i-j)\bmod L)+1}\,u^{(b)}_{k,j},
    \label{eq:circ_naive}
\end{equation}
which needs $L$ multiplications per row and $L^2$ per block.

To illustrate the refactorization, consider $N_{\textnormal{in}}+N = L = 4$, so that $\tilde{\mathbf{u}}_k = [u_1, u_2, u_3, u_4]$ maps onto a single block with generating vector $\mathbf{w} = [w_1, w_2, w_3, w_4]^\top$. The naive evaluation needs four multiplications for each of the four rows, as shown on the left of Fig.~\ref{fig5}. After forming $S = u_1 + u_2 + u_3 + u_4$ once with three additions, each row is rewritten in the factored form on the right of Fig.~\ref{fig5}. The orange term $w_1 S$ is shared by all rows, and each dashed product pairs two input entries under a difference coefficient $(w_j - w_1)$ and is shared by two rows; for example, $(w_4 - w_1)(u_2 + u_4)$ appears in the first and third rows. The remaining bracketed terms are specific to one row and correct the input counted twice by the dashed products. The block therefore needs 9 multiplications instead of 16: one shared by all rows, four shared by two rows, and four row-specific ones.

For a general block size $L$, with $S^{(b)} = \sum\nolimits_{j=1}^{L} u^{(b)}_{k,j}$ computed once and reused by all rows, each output entry becomes
\begin{equation}
    \bigl[\tilde{\mathbf{u}}_k^{(b)}\,\boldsymbol{\Phi}(\mathbf{w}^{(b)})^{\mathsf{T}}\bigr]_i =
    w^{(b)}_1 S^{(b)}
    + \sum\nolimits_{j=2}^{L}\bigl(w^{(b)}_j - w^{(b)}_1\bigr)\,s^{(b)}_{i,j},
    \label{eq:circ_refactored}
\end{equation}
where $s^{(b)}_{i,j}$ is the entry of $\tilde{\mathbf{u}}_k^{(b)}$ selected by the cyclic shift of row $i$. The coefficients $w^{(b)}_j - w^{(b)}_1$ depend only on trained parameters, so they are precomputed once after training and add no per-sample multiplications. Sharing the paired products between rows, as in Fig.~\ref{fig5}, reduces the multiplications per block from 16 to 9 for $L = 4$. For the block size $L = 16$ used in this work, the implemented regrouping requires 144 multiplications per block instead of 256, a saving of 44\%.
The saving is offset by extra additions to form $S^{(b)}$ and the paired sums. Since additions are much cheaper than multiplications on fixed-point hardware, the exchange lowers the net implementation cost.

\section{Proposed Fixed-Point Architectures}
\label{sec:Fixed_point}
\subsection{Design of MRU and CRU with Fixed-Point Considerations}

\begin{figure}[!t]
  \centering
  \includegraphics[width=0.82\columnwidth]{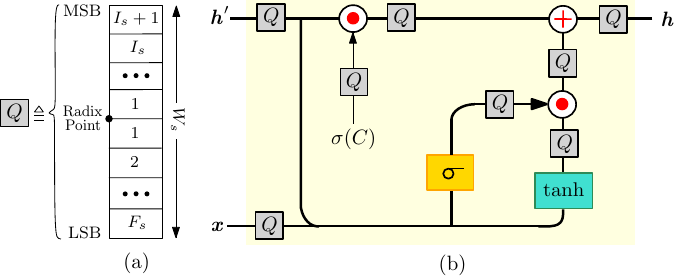}
  \caption{(a) Fixed-point representation of a binary number with word length $W_s = 1 + I_s + F_s$, where $(I_s{+}1, F_s)$ denotes a signed format with $I_s$ integer and $F_s$ fractional bits. (b) Fixed-point MRU datapath structure.}
  \label{fig:fxpMRU}
\end{figure}

The fixed-point design of MRU follows a systematic 
word-length assignment across all intermediate signals, guided by the 
MRU equations and the quantization scheme shown in 
Fig.~\ref{fig:fxpMRU}. Each signal $s$ is represented using the 
notation $(I_s{+}1,\, F_s)$, where $I_s$ and $F_s$ denote the number 
of integer and fractional bits, respectively, and the additional 
$1$ accounts for the sign bit, as illustrated in Fig.~\ref{fig:fxpMRU}(a). The 
total word length is therefore $W_s = I_s + F_s + 1$. The augmented input $\tilde{\mathbf{u}}_k \in \mathbb{R}^{1 \times (N_{\textnormal{in}}+N)}$ and
the recurrent state $\mathbf{h}'_k \in \mathbb{R}^{1 \times N}$ are represented
as $(I_x{+}1, F_x)$ and $(I_h{+}1, F_h)$, respectively, and are
quantized at the RU boundary via the fixed-point quantizer operators
($Q$) shown in Fig.~\ref{fig:fxpMRU}(b). Signals are referred to as \emph{pre-$Q$} when taken before quantization, where intermediate word lengths may grow due to arithmetic operations, and as \emph{post-$Q$} after rounding to a fixed-point format enforced by the quantizer. The gate and candidate 
pre-activations are defined as
\begin{equation}
    \mathbf{p}^{(g)}_k = \tilde{\mathbf{u}}_k W_{g} + \mathbf{b}_{g},
    \qquad
    \mathbf{p}^{(n)}_k = \tilde{\mathbf{u}}_k W_{n} + \mathbf{b}_{n}.
\end{equation}

Each MAC chain accumulates $(N_{\textnormal{in}}+N)$ products. For an input
format $(I_x{+}1, F_x)$ and weight format $(I_w{+}1, F_w)$, each
product occupies $(I_x{+}I_w{+}2,\; F_x{+}F_w)$. Accumulation over
$(N_{\textnormal{in}}+N)$ terms introduces $\lceil\log_2(N_{\textnormal{in}}+N)\rceil$
guard bits in the integer field to prevent overflow, yielding
\begin{equation}
    \mathbf{p}_k \sim
    \bigl(I_x + I_w + \lceil\log_2(N_{\textnormal{in}}+N)\rceil + 2,\;\; F_x + F_w\bigr),
\end{equation}
which is subsequently quantized to $(I_p{+}1, F_p)$ prior to the
nonlinear activation functions.

The sigmoid gate $\mathbf{g}_k = \sigma(\mathbf{p}^{(g)}_k)$ and 
the candidate $\mathbf{n}_k = \tanh(\mathbf{p}^{(n)}_k)$ are computed 
element-wise using the piecewise linear (PWL) approximation of 
\cite{zamanlooy2013efficient}. For a target approximation error 
$\epsilon$, the required fractional precision is 
$F_{\min} = \lceil{-\ln\epsilon}/{\ln 2}\rceil$. Since both outputs 
are bounded within $(-1,1)$, no additional integer magnitude bits are 
required, resulting in formats $(1, F_g)$ for $\mathbf{g}_k$ and 
$(1, F_n)$ for $\mathbf{n}_k$. A quantizer $Q$ enforces these formats 
at the activation outputs. The gated update $\mathbf{g}_k \odot \mathbf{n}_k$ produces a word 
length of $(2,\; F_g{+}F_n)$ due to multiplication, which is then 
quantized to $(I_h{+}1, F_h)$ to match the state format. Similarly, 
the retention term $\sigma(C)\odot\mathbf{h}'_k$, where the scalar 
$\sigma(C)$ is represented as $(1, F_c)$, results in 
$(I_h{+}2,\; F_h{+}F_c)$ before quantization. The state is given by
\begin{equation}
    \mathbf{h}_k = \sigma(C)\odot\mathbf{h}'_k + \mathbf{g}_k\odot\mathbf{n}_k.
\end{equation}
This accumulation requires one additional guard bit in the integer 
field, yielding $(I_h{+}2,\; F_h)$ prior to the final quantization 
step. A concluding $Q$ block rounds the result, with saturation, to 
$(I_h{+}1, F_h)$, ensuring a consistent state representation across 
time steps. Table~\ref{tab:MRU_fixed} summarizes the fixed-point formats at each 
node in the MRU datapath, following the notation of 
Fig.~\ref{fig:fxpMRU}(a). 

The fixed-point design of CRU follows the same 
word-length propagation principles established for MRU, 
with the key distinction arising from its two-stage candidate 
computation. The block-circulant first stage introduces an 
intermediate hidden representation $\boldsymbol{\gamma}_k \in 
\mathbb{R}^{1 \times N_h}$ of dimension $N_h = L$, whose fixed-point
format must be carefully chosen to avoid precision loss before the 
subsequent dense projection. In particular, the $\tanh$ output of 
the first stage feeds directly into a dense matrix-vector multiplication (MVM), 
so the fractional word length assigned to $\boldsymbol{\gamma}_k$ 
propagates into the accumulation width of the second stage and 
influences the overall bit-width budget. A further consideration specific to CRU-R is that the
refactorization replaces the original weights with precomputed
difference coefficients $d_j = w^{(b)}_j - w^{(b)}_1$ and introduces
the input sums $S^{(b)}$. The coefficients are quantized after
training, whereas the sums are formed for every sample; the
word lengths of both should be chosen so that rounding does not
reintroduce quantization error. Beyond these 
structural differences, the static gating pathway and state update 
of CRU are identical in form to those of MRU 
and are handled by the same fixed-point conventions summarized in 
Table~\ref{tab:MRU_fixed}.

\begin{table}[!t]
\centering
\caption{Fixed-Point Word-Length Propagation in the MRU Datapath}
\label{tab:MRU_fixed}
\resizebox{0.90\linewidth}{!}{%
\begin{threeparttable}

\begin{tabular}{l l c c}
\hline
\textbf{Signal} & \textbf{Description} & \textbf{Format $(I_s{+}1,\,F_s)$} & \textbf{Range} \\
\hline
$\tilde{\mathbf{u}}_k$    & Augmented input         & $(I_x{+}1,\; F_x)$           & $\mathbb{R}$ \\
$\mathbf{h}'_k$           & Recurrent state (pre)   & $(I_h{+}1,\; F_h)$           & $(-2^{I_h},\,2^{I_h})$ \\
$W_{g},\,W_n$             & Weight matrices         & $(I_w{+}1,\; F_w)$           & $\mathbb{R}$ \\
$\mathbf{p}^{(g,n)}_k$    & Pre-activation (post-$Q$) & $(I_p{+}1,\; F_p)$        & $\mathbb{R}$ \\
$\mathbf{g}_k$            & Sigmoid output (post-$Q$) & $(1,\; F_g)$               & $(0,1)$ \\
$\mathbf{n}_k$            & Tanh output (post-$Q$)  & $(1,\; F_n)$                 & $(-1,1)$ \\
$\sigma(C)$               & Retention scalar        & $(1,\; F_c)$                 & $(0,1)$ \\
$\mathbf{g}_k\odot\mathbf{n}_k$ & Gated update (pre-$Q$) & $(2,\; F_g{+}F_n)$      & $(-1,1)$ \\
$\sigma(C)\odot\mathbf{h}'_k$   & Retained state (pre-$Q$) & $(I_h{+}2,\; F_h{+}F_c)$ & $(-2^{I_h},\,2^{I_h})$ \\
$\mathbf{h}_k$            & State sum (pre-$Q$)     & $(I_h{+}2,\; F_h)$           & $\mathbb{R}$ \\
$\mathbf{h}_k$            & Updated state (post-$Q$)& $(I_h{+}1,\; F_h)$           & $(-2^{I_h},\,2^{I_h})$ \\
\hline
\end{tabular}

\end{threeparttable}
}
\end{table}
\begin{table}[!t]
\centering
\caption{Fixed-Point Word-Length Propagation: Pre-Processing Datapath}
\label{tab:preproc_fixed}
\resizebox{1\linewidth}{!}{%
\begin{threeparttable}
\begin{tabular}{l l c c}
\hline
\textbf{Signal} & \textbf{Description} & \textbf{Format $(I_s{+}1,\,F_s)$} & \textbf{Range} \\
\hline
$\xi_{I,k},\,\xi_{Q,k}$              & $I/Q$ baseband input               & $(I_x{+}1,\;F_x)$                                      & $\mathbb{R}$        \\
$\xi_{I,k}^2+\xi_{Q,k}^2$            & Squared envelope (pre-$Q$)         & $(2I_x{+}3,\;2F_x)$                                    & $\mathbb{R}_{\geq 0}$ \\
$e_k = |\xi_k|$                       & Envelope magn. (post-$Q$)      & $(I_x{+}1,\;F_x)$                                      & $\mathbb{R}_{\geq 0}$ \\
$e_k^{2r-1}$                       & Envelope poly. terms          & $(I_e{+}1,\;F_e)$                                      & $\mathbb{R}_{\geq 0}$ \\
$\rho_k = \xi_k^*/|\xi_k|$           & Derotation factor (post-$Q$)       & $(1,\;F_\rho)$                                          & $[-1,1]$            \\
$\rho_k\,\xi_{k-m}$                  & Derotated history (pre-$Q$)        & $(I_x{+}2,\;F_\rho{+}F_x)$                   & $\mathbb{R}$        \\
$\hat{\mathbf{X}}^{(\cdot)}_k$       & Normalized input (post-$Q$)        & $(I_x{+}1,\;F_x)$                                      & $\mathbb{R}$        \\
$\mathbf{W}_F$                        & FIR filter coefficients            & $(I_w{+}1,\;F_w)$                                      & $\mathbb{C}$        \\
$[\mathbf{X}^M_k\,\mathbf{W}_F]_p$   & FIR output (pre-$Q$)              & $(I_x{+}I_w{+}\lceil\log_2(M{+}1)\rceil{+}2,$          & $\mathbb{C}$        \\
                                      &                                    & $\quad F_x{+}F_w)$                                      &                     \\
$\rho_k\,\mathbf{h}'_k$              & Derotated state (pre-$Q$)          & $(I_h{+}2,\;F_\rho{+}F_h)$                   & $\mathbb{R}$            \\
$\rho_k\,\mathbf{h}'_k$              & Derotated state (post-$Q$)         & $(I_h{+}1,\;F_h)$                                      & $(-2^{I_h},\,2^{I_h})$  \\
\hline
\end{tabular}
\end{threeparttable}
}
\end{table}

\subsection{Design of Fixed-Point Pre-Processing Units}
\label{sec:fxp_preproc}

Beyond the recurrent unit, the phase normalization, input embedding, 
and optional FIR filtering stages introduce fixed-point operations 
that must be accounted for in the complete hardware datapath. 
Several involve nonlinear or division-like computations that are 
individually more expensive than a multiply--accumulate. The instantaneous envelope $e_k = |\xi_k| = \sqrt{\xi_{I,k}^2 + 
\xi_{Q,k}^2}$ is the first such unit. The squared sum follows the 
same word-length growth as the recurrent MAC chain: inputs 
$(I_x{+}1, F_x)$ yield a pre-truncation format of $(2I_x{+}3,\, 2F_x)$. 
The square root in $e_k$ and the normalization in $\rho_k = \xi_k^{*}/|\xi_k|$ share one coordinate rotation digital computer (CORDIC) unit~\cite{meher2009cordic}, which avoids a dedicated square-root unit and divider in the recurrent datapath. The unit computes the magnitude and phase of $\xi_k$ in vectoring mode and then generates the unit phasor $\rho_k$ in rotation mode, so no division is needed. It executes once per sample, and its outputs feed the input-history and state-rotation multiplications. The output $\rho_k$ is bounded 
within $[-1,1]$ and represented as $(1, F_\rho)$, consistent with 
the gate and candidate formats in Table~\ref{tab:MRU_fixed}. 
The word length of $e_k$ is matched to $(I_x{+}1, F_x)$ to 
preserve fractional precision through the higher-order envelope 
terms $e_k^3, \ldots, e_k^{2R-1}$, since each successive power 
amplifies quantization error multiplicatively. Applying $\rho_k$ to the input history $\mathbf{X}^{(\cdot)}_k$ 
and recurrent state $\mathbf{h}'_k$ expands each complex 
scalar--vector product into four real multiplications and two 
additions, with pre-truncation format $(I_h{+}2,\, F_\rho{+}F_h)$,
rounded to $(I_h{+}1, F_h)$. The fractional word length at 
this truncation is kept conservative, as rounding errors in 
state derotation accumulate across time steps and degrade 
the phase coherence of the $I/Q$ memory. When FIR filtering is employed, each of the $P$ filter outputs 
accumulates $M{+}1$ complex MACs, introducing  
$\lceil\log_2(M{+}1)\rceil$ integer guard bits, yielding 
$(I_x{+}I_w{+}\lceil\log_2(M{+}1)\rceil{+}2,\, F_x{+}F_w)$ 
pre-truncation. The coefficients $\mathbf{W}_F$ are quantized to $(I_w{+}1, F_w)$ during fixed-point training, with the fractional 
word length chosen to preserve spectral selectivity. A quantizer $Q$ at the filter output rounds the result to $(I_x{+}1, F_x)$, ensuring a consistently formatted input to the recurrent unit. Table~\ref{tab:preproc_fixed} summarizes the fixed-point formats 
of all principal signals in the pre-processing datapath, which 
are integrated into the VORTEX datapath alongside the 
recurrent unit.

\subsection{Hardware Architecture of the DPD Core}
\label{sec:hw_arch}

The hardware is derived directly from the trained fixed-point models, so the arithmetic of the deployed datapath is identical to that of the trained and evaluated model; only the segmented processing of the input stream, described below, differs.
After the fixed-point training of Section~\ref{sec:training}, a short
fine-tuning stage replaces the quantizers with hardware-exact (HW-exact)
arithmetic: rounding, saturation, the MVM accumulator widths, and the CORDIC
evaluation of $\rho_k$. The resulting HW-exact fixed-point model matches the
hardware bit for bit. It exports the word lengths and trained parameters that
parameterize the SystemVerilog datapath, and the register-transfer level (RTL) design is verified against it with no difference in the least significant bit. A single RTL description thus serves the MRU, CRU,
and CRU-R at any $W$. Because the weights are fixed at synthesis, every weight
product becomes a constant multiplication: no weight memory is needed, and
trivial constants reduce to shifts, at the cost of re-synthesis whenever the
model is retrained.

\begin{figure*}[!t]
  \centering
  \includegraphics[width=0.88\textwidth]{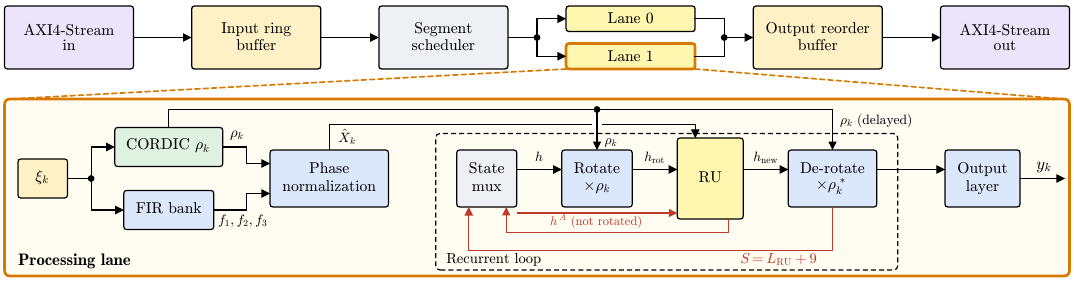}
  \caption{Hardware architecture of the DPD core. $\xi_k$: input sample; $\rho_k$: CORDIC phase factor; $f_1, f_2, f_3$: outputs of the $P=3$ FIR filters; $\hat{X}_k$: phase-normalized RU input; $h$, $h^{A}$: recurrent and envelope states (the latter bypass the rotations); $y_k$: output; $S = L_{\textnormal{RU}} + 9$: loop latency, equal to the number of interleaved segment streams per lane, where $L_{\textnormal{RU}}$ is the RU pipeline latency in clock cycles.}
  \label{fig:system_lane}
\end{figure*}

Fig.~\ref{fig:system_lane} shows the top-level hardware architecture of the DPD core. AXI4-Stream interfaces \cite{arm2020introduction} carry two complex samples per beat. An input ring buffer and a segment scheduler feed $N_{\textnormal{lane}} = 2$ identical processing lanes, and an output reorder buffer restores the time order. Within a lane, a pipelined CORDIC (14 iterations, latency 16) computes $\rho_k$ of~\eqref{eq:derotation} without a divider, in parallel with the $P = 3$ complex 16-tap FIR filters of~\eqref{eq:fir_input} (latency 9). The current sample and the filter outputs are then rotated by $\rho_k$ to form the $N_{\textnormal{in}} = 8$ real RU inputs $\hat{X}_k$. In the recurrent loop, the state multiplexer feeds back the updated state, or the zero state at the start of a segment. The $I/Q$ state is rotated by $\rho_k$ before the RU and de-rotated by $\rho_k^{*}$ after it, as in~\eqref{eq:boundary_in}--\eqref{eq:boundary_out}, at four cycles each, while the $N_{\textnormal{A}} = 3$ envelope states bypass both rotations. The phase factor $\rho_k$ is delayed to stay aligned with the loop. The updated state returns to the multiplexer and also drives the output layer, which produces $y_k$. The loop latency ($S$) is
\begin{equation}
  S = L_{\textnormal{RU}} + 9,
  \label{eq:S}
\end{equation}

\begin{figure}[!t]
  \centering
  \includegraphics[width=0.90\columnwidth]{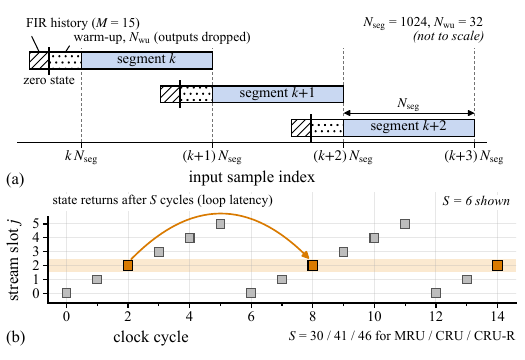}
  \caption{(a) Segmentation of the input stream into segments of $N_{\textnormal{seg}}$ samples with $M$ FIR-history and $N_{\textnormal{wu}}$ warm-up samples. (b) Interleaving of $S$ segment streams in one lane (SEG $= N_{\textnormal{seg}}$, WU $= N_{\textnormal{wu}}$).}
  \label{fig:segments}
\end{figure}

\noindent where $L_{\textnormal{RU}}$ is the RU pipeline latency and the nine additional stages come from the two rotations and the multiplexer ($4+4+1$). Equation~\eqref{eq:S} exposes the key trade-off of the architecture: additional stages inside the loop do not reduce throughput, but each increases $S$ and thereby buffer memory and latency.

The loop through rotation, RU, and de-rotation spans tens of pipeline stages, yet $\mathbf{h}_k$ is required before $\mathbf{h}_{k+1}$ can be computed in~\eqref{eq:unified}. A nonlinear recurrence, unlike a linear IIR filter, admits no general look-ahead transformation, so a single stream cannot be processed at one sample per clock, and parallelism is instead exploited across time. As shown in Fig.~\ref{fig:segments}(a), the input is cut into segments of $N_{\textnormal{seg}}$ samples, each processed as an independent stream that starts from a zero state $N_{\textnormal{wu}}$ samples early (warm-up, outputs dropped) and reads the $M = 15$ preceding samples as FIR history. As shown in Fig.~\ref{fig:segments}(b), each lane interleaves $S$ such streams, taking one sample from each in turn. Because $S$ equals the loop latency, the state of a stream returns exactly when its next sample is due and circulates in the pipeline registers without a separate state memory. The sustained rate is
\begin{equation}
  R = \frac{N_{\textnormal{lane}}\,N_{\textnormal{seg}}}{N_{\textnormal{seg}} + N_{\textnormal{wu}} + M}
    \quad \text{(samples per clock cycle)},
  \label{eq:rate}
\end{equation}
i.e., $R = 1.912$ and $611.9$~MSa/s at $f_{\textnormal{clk}} = 320$~MHz for $N_{\textnormal{seg}} = 1024$ and $N_{\textnormal{wu}} = 32$, with 4.4\% of the cycles spent on warm-up and FIR history.

\begin{table}[!t]
\centering
\renewcommand{\arraystretch}{1.0}
\caption{Parameters and FLOPs per Sample of DPD Recurrent Units}
\label{tab:complexity}
\resizebox{0.76\linewidth}{!}{%
\begin{threeparttable}
\begin{tabular}{l|l|l}
\hline
\textbf{Unit} & \textbf{Parameters} & \textbf{FLOPs} (per sample) \\ \hline
JANET~\cite{van2018unreasonable} & $2N(N_{\textnormal{c}} + 1)$ & $4NN_{\textnormal{c}} + 13N$ \\ \hline
RRU~\cite{fischer2025} & $N(N_{\textnormal{c}} + 2) + 1$ & $2NN_{\textnormal{c}} + 8N$ \\ \hline
Deep-RRU~\cite{fischer2025} & $N_{\textnormal{c}}N_h + P_2$ & $2N_{\textnormal{c}}N_h + F_2$ \\ \hline
MRU & $2N(N_{\textnormal{c}} + 1) + 1$ & $4NN_{\textnormal{c}} + 13N$ \\ \hline
CRU & $N_{\textnormal{c}} + P_2$ & $BL^2 + F_2$ \\ \hline
CRU-R & same as CRU & $144B + F_2$\,($L=16$) \\ \hline
\end{tabular}
\begin{tablenotes}\footnotesize
\item $N_{\textnormal{c}} = N_{\textnormal{in}}+N$; $N_{\textnormal{in}}$: input features; $N$: hidden size, including the envelope states; $N_h$: intermediate size ($=L$ in the CRU); $L$: circulant block size; $B = \lceil N_{\textnormal{c}}/L\rceil$. $P_2 = N_h(N+1) + 2N + 1$ and $F_2 = 2N_hN + 5N_h + 8N$ are shared by the Deep-RRU, CRU, and CRU-R; the $+1$ is the scalar $C$. The circulant stage stores $N_{\textnormal{c}}$ values, and its FLOPs count multiplications only, about half of which the refactorization in~\eqref{eq:circ_refactored} removes. Per element: bias 1 FLOP, sigmoid or $\tanh$ 4, gated update 3; dense products 2 per weight.
\end{tablenotes}
\end{threeparttable}
}
\end{table}

\section{Results and Discussion}
\label{sec:results}

\subsection{Comparison of Computational Complexities}
Table~\ref{tab:complexity} compares the computational complexities of different DPD RUs, namely JANET~\cite{van2018unreasonable}, RRU/Deep-RRU~\cite{fischer2025}, and the proposed MRU, CRU and CRU-R, in terms of the number of parameters and FLOPs per sample. The counts cover the RUs only and exclude the input pre-processing and the output layer. The numerical values given in this subsection correspond to the configuration used in this work, in which the recurrent unit receives eight input features from the preprocessing stage and has 33 hidden states (including the three envelope states), with a block size and intermediate layer width of 16. The proposed designs take two different routes to a better complexity--performance trade-off: the MRU gains modeling flexibility without enlarging the model, whereas the CRU and CRU-R shrink the dominant input projection.

The MRU keeps the two dense projection matrices of JANET, but replaces its coupled forget and update gates with a single scalar retention parameter and a separate input-dependent gate. Its cost is therefore practically identical to that of JANET, with 2773 parameters against 2772 and the same 5841 FLOPs per sample. The MRU thus provides a more flexible state update at no additional computational cost, and its accuracy benefits are evaluated in Section~\ref{sec:training}. The RRU and Deep-RRU instead reduce cost by simplifying the update itself. The RRU uses a single tanh layer with a shared scalar retention parameter and a ReZero vector, so its gates are static and do not depend on the input. It requires 1420 parameters and 2970 FLOPs, roughly half of JANET and the MRU. The Deep-RRU inserts an intermediate layer between the input and the update, which lowers the cost further to 1267 parameters and 2712 FLOPs.

The CRU follows a different strategy. Rather than simplifying the recurrent update, it replaces the dense input projection of the Deep-RRU with a block-circulant one, and keeps a small dense layer to restore capacity. Each circulant block is described by a single vector of the block length, so the projection stores one scalar per input entry instead of a full matrix. This reduces the CRU to 652 parameters, the most compact RU in the comparison: 76\% fewer than JANET and 49\% fewer than the Deep-RRU. With a direct evaluation of the circulant blocks, the CRU needs 2168 FLOPs per sample, which is 63\% fewer than JANET and 20\% fewer than the Deep-RRU.

The CRU-R shares the architecture and parameters of the CRU, but evaluates the circulant stage with the refactorized form, which replaces part of the multiplications with additions. For the block size of 16 used here, the saving is 44\% of the circulant multiplications rather than the full 50\%, which lowers the total to 1832 FLOPs per sample, 15\% below the CRU and 32\% below the Deep-RRU. The overall gain is limited because the dense layer now dominates the cost, accounting for about half of the CRU's FLOPs and nearly 60\% of the CRU-R's. FLOPs also do not capture the whole hardware cost. The loop latency is 30, 41 and 46 cycles for the MRU, CRU and CRU-R, respectively, and each additional stage in the recurrent loop increases the buffer memory, as discussed in Section~\ref{sec:hw_arch}.

\subsection{Training Settings and Outputs}
\label{sec:training}
\begin{table}[!t]
\centering
\renewcommand{\arraystretch}{1.1}
\caption{Training Parameter Settings}
\label{tab:training_settings}
\resizebox{0.70\linewidth}{!}{%
\begin{threeparttable}
\begin{tabular}{l|l}
\hline
\textbf{Parameter} & \textbf{Value} \\ \hline
Dataset~\cite{wu2024opendpd} & Doherty PA at 200MHz \\ \hline
Input memory & 16 complex samples, 3 FIR filters \\ \hline
State dimensions & $N = 33$ ($2 \times 15 + 3$) \\ \hline
Phase normalization & Enabled \\ \hline
Network depth & 1 recurrent layer \\ \hline
Optimizer, loss & AdamW, MSE \\ \hline
Learning rate & $5\times10^{-4}$ \\ \hline
Batch size & 256 \\ \hline
Epochs & 300 (float) + 100 (fixed) \\ \hline
Word length $W$ & 8, 12, 14 bits \\ \hline
Activations & PWL with 32 segments \\ \hline
\end{tabular}
\end{threeparttable}
}
\end{table}

All models are trained and evaluated on the Doherty PA dataset~\cite{wu2024opendpd},
measured from a 40-nm CMOS digital transmitter at 2.4~GHz with a 200-MHz signal
bandwidth and sampled at 800~MSa/s. The proposed MRU, CRU and CRU-R and the
existing JANET~\cite{van2018unreasonable} and RRU/Deep-RRU~\cite{fischer2025}
are implemented in PyTorch and trained against a GRU behavioral model of the PA
with 23 hidden units fitted to the measured data. All units use identical input
preprocessing, recurrent-state dimensions, data partitioning and optimization
settings. Preprocessing uses a 16-sample complex memory window with three
trainable FIR filters and a residual path retaining the current unfiltered
sample, giving an eight-dimensional recurrent input. The recurrent state
comprises 15 in-phase, 15 quadrature and 3 envelope states, i.e.,
$N = 2 \times 15 + 3 = 33$. The $I/Q$ states are phase-normalized at every time
step, whereas the envelope states are propagated without rotation.
CRU, CRU-R and Deep-RRU use 16 neurons in the intermediate layer
($N_h = L = 16$ for CRU and CRU-R), and all architectures consist of a single
recurrent layer. Table~\ref{tab:training_settings} summarizes the settings common to all units.

Training uses the AdamW optimizer with a mean squared error (MSE) loss, a constant learning rate of
$5\times10^{-4}$ and a batch size of 256. The PA model is frozen during DPD
training, and the loss in~\eqref{eq:loss} is computed between the gain-normalized PA-model output and the DPD input. The dataset is split into training (60\%), validation (20\%) and test (20\%) sets. The global random
seed is fixed to 0 and gradient clipping with a threshold of 200 is applied.
Training frames are shuffled at every epoch, while validation and test frames
remain fixed. Each unit is first trained for 300 epochs in floating point.
Starting from this model, fixed-point training is run for 100 epochs at
$W \in \{8, 12, 14\}$ with the fixed-point architectures of
Section~\ref{sec:Fixed_point}, PWL activations with 32 segments and the
straight-through estimator. For the MRU, CRU and CRU-R, a further 100-epoch fine-tuning in HW-exact mode
makes the network bit-exact with the RTL. In every training stage the checkpoint with the best validation ACPR is
retained, and results are reported on the test set as NMSE in dB, ACPR in dBc
(mean of the lower and upper adjacent channels) and EVM in \%.

CRU-R and CRU share the same floating-point model and differ only in inference,
where CRU-R applies the refactorization~\eqref{eq:circ_refactored} of the
block-circulant MVM. The two forms are equivalent in infinite precision but not
in fixed point: the refactored form sums the input entries into a block sum
before scaling, and the difference coefficients can be small when the
corresponding weights are close in value, which reduces their relative precision
after quantization. CRU-R therefore has its own fixed-point training and uses a
wider accumulator in the circulant stage (33 instead of 30 bits at $W = 14$).

\begin{table}[!t]
\centering
\renewcommand{\arraystretch}{1.1}
\caption{Accuracy Results of Different DPD RUs in Floating- and Fixed-Point Training with Doherty PA at 200MHz}
\label{tab:quant}
\resizebox{1\linewidth}{!}{%
\begin{threeparttable}
\begin{tabular}{l|l|l|c|c|c|c|c|c}
\hline
& \textbf{Stage} & \textbf{Metric} & \textbf{JANET}~\cite{van2018unreasonable} & \textbf{RRU}~\cite{fischer2025} & \textbf{Deep-RRU}~\cite{fischer2025} & \textbf{MRU} & \textbf{CRU} & \textbf{CRU-R} \\ \cline{1-9}
& \multicolumn{2}{c|}{Params} & 2964 & 1546 & 1393 & 2965 & 778 & 778 \\ \hline

\parbox[t]{3mm}{\multirow{3}{*}{\rotatebox[origin=c]{90}{Float}}}
& \multicolumn{2}{l|}{NMSE} & $-42.5$ & $-43.4$ & $-40.5$ & $-42.0$ & $-37.9$ & $-37.9$ \\ \cline{2-9}
& \multicolumn{2}{l|}{ACPR} & $-47.0$ & $-49.1$ & $-48.6$ & $-48.4$ & $-44.8$ & $-44.8$ \\ \cline{2-9}
& \multicolumn{2}{l|}{EVM} & 0.56 & 0.46 & 0.78 & 0.59 & 1.02 & 1.02 \\ \hline

\parbox[t]{3mm}{\multirow{9}{*}{\rotatebox[origin=c]{90}{$W = 8$}}}
& \multirow{3}{*}{PWL-32} & NMSE & $-28.6$ & $-30.5$ & $-29.8$ & $-30.1$ & $-28.9$ & $-28.6$ \\ \cline{3-9}
& & ACPR & $-36.2$ & $-37.0$ & $-36.9$ & $-36.4$ & $-34.7$ & $-35.1$ \\ \cline{3-9}
& & EVM & 2.71 & 1.84 & 1.93 & 1.86 & 2.35 & 2.59 \\ \cline{2-9}
& \multirow{3}{*}{HW-exact} & NMSE & \multicolumn{3}{c|}{\multirow{3}{*}{--}} & $-30.1$ & $-29.5$ & $-29.5$ \\ \cline{3-3} \cline{7-9}
& & ACPR & \multicolumn{3}{c|}{} & $-36.3$ & $-36.2$ & $-36.0$ \\ \cline{3-3} \cline{7-9}
& & EVM & \multicolumn{3}{c|}{} & 1.86 & 2.21 & 2.18 \\ \cline{2-9}
& \multirow{3}{*}{RTL\tnote{a}} & NMSE & \multicolumn{3}{c|}{\multirow{3}{*}{--}} & $-30.1$ & $-28.1$ & $-28.1$ \\ \cline{3-3} \cline{7-9}
& & ACPR & \multicolumn{3}{c|}{} & $-36.6$ & $-35.1$ & $-35.9$ \\ \cline{3-3} \cline{7-9}
& & EVM & \multicolumn{3}{c|}{} & 1.89 & 2.92 & 2.94 \\ \hline

\parbox[t]{3mm}{\multirow{9}{*}{\rotatebox[origin=c]{90}{$W = 12$}}}
& \multirow{3}{*}{PWL-32} & NMSE & $-39.5$ & $-41.4$ & $-39.1$ & $-41.1$ & $-37.8$ & $-37.7$ \\ \cline{3-9}
& & ACPR & $-45.9$ & $-47.8$ & $-46.4$ & $-47.3$ & $-44.5$ & $-44.6$ \\ \cline{3-9}
& & EVM & 0.78 & 0.55 & 0.85 & 0.65 & 1.02 & 1.04 \\ \cline{2-9}
& \multirow{3}{*}{HW-exact} & NMSE & \multicolumn{3}{c|}{\multirow{3}{*}{--}} & $\mathbf{-42.1}$ & $-38.0$ & $-37.8$ \\ \cline{3-3} \cline{7-9}
& & ACPR & \multicolumn{3}{c|}{} & $\mathbf{-48.0}$ & $-44.9$ & $-44.6$ \\ \cline{3-3} \cline{7-9}
& & EVM & \multicolumn{3}{c|}{} & \textbf{0.54} & 1.00 & 1.01 \\ \cline{2-9}
& \multirow{3}{*}{RTL\tnote{a}} & NMSE & \multicolumn{3}{c|}{\multirow{3}{*}{--}} & $\mathbf{-41.7}$ & $-37.8$ & $-37.5$ \\ \cline{3-3} \cline{7-9}
& & ACPR & \multicolumn{3}{c|}{} & $\mathbf{-47.9}$ & $-44.7$ & $-44.6$ \\ \cline{3-3} \cline{7-9}
& & EVM & \multicolumn{3}{c|}{} & 0.57 & 1.03 & 1.06 \\ \hline

\parbox[t]{3mm}{\multirow{9}{*}{\rotatebox[origin=c]{90}{$W = 14$}}}
& \multirow{3}{*}{PWL-32} & NMSE & $-42.7$ & $-43.3$ & $-41.6$ & $\mathbf{-43.5}$ & $-38.4$ & $-38.4$ \\ \cline{3-9}
& & ACPR & $-48.9$ & $-49.2$ & $-49.6$ & $-49.6$ & $-45.4$ & $-45.4$ \\ \cline{3-9}
& & EVM & 0.58 & 0.46 & 0.66 & 0.49 & 0.95 & 0.95 \\ \cline{2-9}
& \multirow{3}{*}{HW-exact} & NMSE & \multicolumn{3}{c|}{\multirow{3}{*}{--}} & $\mathbf{-43.7}$ & $-38.6$ & $-38.5$ \\ \cline{3-3} \cline{7-9}
& & ACPR & \multicolumn{3}{c|}{} & $\mathbf{-49.8}$ & $-45.5$ & $-45.4$ \\ \cline{3-3} \cline{7-9}
& & EVM & \multicolumn{3}{c|}{} & 0.48 & 0.93 & 0.94 \\ \cline{2-9}
& \multirow{3}{*}{RTL\tnote{a}} & NMSE & \multicolumn{3}{c|}{\multirow{3}{*}{--}} & $-43.3$ & $-38.5$ & $-38.4$ \\ \cline{3-3} \cline{7-9}
& & ACPR & \multicolumn{3}{c|}{} & $-49.6$ & $-45.5$ & $-45.3$ \\ \cline{3-3} \cline{7-9}
& & EVM & \multicolumn{3}{c|}{} & 0.49 & 0.94 & 0.95 \\ \hline
\end{tabular}
\begin{tablenotes}\footnotesize
\item NMSE in dB, ACPR in dBc (mean of the lower and upper adjacent channels), EVM in \%. Params: total trainable parameters, including the FIR filters and the output layer; the counts for the RU alone are given in Table~\ref{tab:complexity}. PWL-32: fixed-point training at $W$ bits with 32-segment PWL activations; HW-exact: further fine-tuning in the HW-exact mode (MRU, CRU and CRU-R only). Bold: MRU/CRU/CRU-R value strictly better than all existing designs (JANET, RRU, Deep-RRU) at the same $W$ and metric. $^{\textnormal{a}}$ RTL (bit-exact) output with $N_{\textnormal{seg}} = 1024$ and $N_{\textnormal{wu}} = 32$ for all 7680 test samples of the dataset, evaluated through the PA model.
\end{tablenotes}
\end{threeparttable}
}
\end{table}

Table~\ref{tab:quant} lists the results for floating point (Float), fixed-point
training with 32-segment PWL activations (PWL-32), HW-exact fine-tuning
(HW-exact) and bit-exact RTL simulation. JANET, RRU and Deep-RRU serve as
software baselines and are therefore reported only for Float and PWL-32. Without
DPD, the ACPR is $-31.5$~dBc. In floating point, all six units reduce it to
between $-44.8$ and $-49.1$~dBc, with RRU the most accurate overall. MRU and
JANET, with about 2965 parameters each, come close, whereas CRU is about 4~dB
behind them in NMSE but needs only 778 parameters, a quarter as many. CRU-R
matches CRU exactly, since the refactorization changes nothing in floating
point.

Fig.~\ref{fig:convergence} shows the validation curves of MRU, CRU and CRU-R for
floating-point training and for fixed-point training at $W = 14$. In floating
point, all three improve rapidly during the first 30 epochs. CRU and CRU-R share
the same training, so their curves coincide. They flatten out after roughly 100
epochs, which points to the limited capacity of the circulant structure rather
than to insufficient training. MRU improves more slowly at first, overtakes them early on and is still improving at epoch 300. The EVM and ACPR curves follow the same trend. In
fixed-point training at $W = 14$, the curves start close to where the
floating-point training ended, confirming that 14 bits cost little accuracy. CRU
and CRU-R remain smooth and almost identical, whereas MRU stays well below them
but is noisier, with occasional isolated spikes. These do not affect the
reported results, since the checkpoint with the best validation ACPR is
retained.

Reducing the word length affects the units very differently. At $W = 8$, every
unit loses between 9 and 14~dB of NMSE relative to floating point, with the
circulant units losing the least and JANET the most. At $W = 12$, the dense units
are still 0.9 to 3.0~dB away from their floating-point result, while the
circulant units are within 0.2~dB. At $W = 14$, all units are within 0.1~dB of
floating point or better. At this word length, MRU has the best NMSE and,
together with Deep-RRU, the best ACPR, while RRU keeps the best EVM. MRU is also
more robust to quantization than JANET at the same size: at $W = 12$ it loses
0.9~dB, against 3.0~dB for JANET. At $W = 14$, several units even exceed their floating-point accuracy, by up to 1.5~dB for MRU. This gain stems from the 100 additional epochs of fixed-point training rather than from quantization, since the floating-point training had not fully converged after 300 epochs, as noted above for MRU.

\addtocounter{figure}{1}   %
\begin{figure*}[!t]
  \centering
  \includegraphics[width=0.98\textwidth]{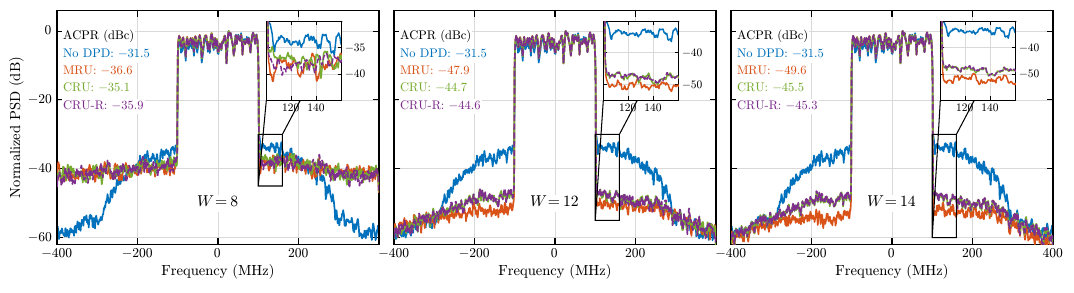}
  \caption{Normalized PSD of the PA output without DPD and with DPD based on MRU, CRU and CRU-R at $W \in \{8, 12, 14\}$.}
  \label{fig:psd_hw}
\end{figure*}

\addtocounter{figure}{-2}  %
\begin{figure}[!t]
  \centering
  \includegraphics[width=1\columnwidth]{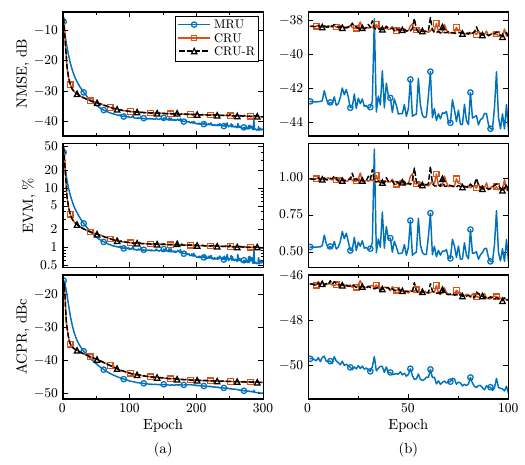}
  \caption{Validation NMSE, EVM and ACPR versus training epoch for MRU, CRU and CRU-R: (a) floating-point training (CRU-R is the refactored CRU model and shares its training), (b) fixed-point training at $W = 14$.}
  \label{fig:convergence}
\end{figure}
\addtocounter{figure}{1}   %

HW-exact fine-tuning, applied to MRU, CRU and CRU-R, changes NMSE and ACPR by at
most 1.5~dB, mostly for the better. The gains appear at the lower word lengths
and are negligible at $W = 14$. At $W = 8$, it improves CRU and CRU-R by up to
0.9~dB in NMSE and up to 1.5~dB in ACPR, whereas MRU is practically unchanged.
At $W = 12$, MRU gains 1.0~dB in NMSE and 0.7~dB in ACPR. After this step, MRU
outperforms all baselines (evaluated at PWL-32) in NMSE and ACPR at $W = 12$ and
14, and also in EVM at $W = 12$, but not at $W = 8$. CRU and CRU-R stay within
0.4~dB of each other in both NMSE and ACPR in the PWL-32 and HW-exact results at
every word length, so the refactorization has little effect on quantization
robustness.

The HW-exact and RTL rows of Table~\mbox{\ref{tab:quant}} share the same
trained parameters and integer arithmetic. Each hardware block and the complete
DPD core are verified in RTL simulation against the golden model for all three
units at $W = 8$, 12 and 14, and the outputs over the complete 7680-sample test
record are bit-exact. The two rows therefore differ only in how the test signal
is processed. The HW-exact results come from the training framework, where the
test set is evaluated as three independent 2560-sample frames, each starting from
zero state as during training. The RTL core instead processes the test set as one
continuous record in segments of $N_{\textnormal{seg}} = 1024$ samples with
$N_{\textnormal{wu}} = 32$ warm-up samples, and its output is scored through the PA
model on the same three frames. As a result, the RTL results stay within 0.5~dB
of the HW-exact ones at $W = 12$ and 14. At $W = 8$, the differences are larger,
up to 1.4~dB for the NMSE of CRU, and CRU and CRU-R differ by 0.8~dB in ACPR,
the only noticeable gap between the two.

Fig.~\ref{fig:psd_hw} shows the normalized power spectral density (PSD) of the PA output without DPD and
with the RTL outputs of MRU, CRU and CRU-R at the three word lengths. Without
DPD, the spectral regrowth of the Doherty PA extends well into the adjacent
channels, which corresponds to the ACPR of $-31.5$~dBc. At $W = 8$, all three
units suppress this regrowth only moderately, to between $-35$ and $-37$~dBc,
and their PSDs nearly coincide. Beyond $\pm 200$~MHz, the PSD floor with DPD
lies above that of the uncorrected signal, which indicates that the 8-bit
quantization noise, rather than the network capacity, limits the linearization.
At $W = 12$, this floor drops and the units separate: the PSD of MRU is about
3~dB lower in the adjacent channels than those of CRU and CRU-R, in line with
their ACPR in Table~\ref{tab:quant}. At $W = 14$, the gap widens to about 4~dB,
with MRU reaching $-49.6$~dBc against $-45.5$~dBc for CRU, while the PSDs of CRU
and CRU-R remain almost identical. The larger capacity of MRU therefore pays off
only once the word length is long enough that quantization noise no longer
dominates.

\subsection{FPGA Results}

Table~\ref{tab:fpga} summarizes the FPGA results of MRU, CRU,
and CRU-R at $W = 14$ on the AMD RFSoC 4x2 (XCZU48DR). All designs are implemented with AMD Vivado 2022.2 using two lanes, $N_{\textnormal{seg}} = 1024$ and
$N_{\textnormal{wu}} = 32$, and operate at 320~MHz without timing violations,
which gives a sustained throughput of 611.9~MSa/s by~\eqref{eq:rate}. Since
the throughput is identical, the designs are compared in terms of resource
utilization, dynamic power, and two figures of merit: the logic efficiency (GOP/s per thousand lookup tables, GOP/s/kLUT) and the energy efficiency (MSa/s/W). Dynamic power is obtained from the Vivado power report with switching activity from post-implementation simulation of the test record.

The MRU has the highest logic utilization. Its dense gate and candidate
product requires 2706 multipliers per lane, which exceeds the available digital signal processing (DSP) slices, so 1174 of them per lane are implemented as shift-and-add logic in
LUTs. By replacing the dense input projection with a block-circulant one, the
CRU reduces the LUT and flip-flop (FF) counts by approximately 67\% and 72\% relative to
the MRU, and the CRU-R by approximately 64\% and 68\%. The CRU-R requires
approximately 11\% more LUTs than the CRU because the refactorization adds
block sums, adders and register copies of the shared product. Block RAM (BRAM) usage follows the number of interleaved streams $S$, since the segment buffers scale
with the loop latency: the MRU uses the fewest tiles ($S = 30$), followed by
the CRU ($S = 41$) and the CRU-R ($S = 46$).

\begin{table}[!t]
\centering
\renewcommand{\arraystretch}{1}
\caption{FPGA Results of the Proposed DPD RUs on \\the RFSoC 4x2 (XCZU48DR) at 320~MHz for $W = 14$}
\label{tab:fpga}
\resizebox{0.79\linewidth}{!}{%
\begin{threeparttable}
\begin{tabular}{l|c|c|c}
\hline
\textbf{Metric} & \textbf{MRU} & \textbf{CRU} & \textbf{CRU-R} \\ \hline
LUTs                              & 327\,696 & 106\,746 & 118\,402 \\ \cline{1-4}
FFs                               & 380\,011 & 107\,045 & 122\,447 \\ \cline{1-4}
DSP slices                        & 3990     & 3288     & 1834     \\ \cline{1-4}
BRAM tiles                        & 320      & 427      & 480      \\ \hline
Throughput (MSa/s)                & 611.9    & 611.9    & 611.9    \\ \cline{1-4}
Dynamic power (W)                 & 36.38    & 14.89    & 13.80    \\ \hline
Logic efficiency\tnote{a} (GOP/s/kLUT) & 10.91 & 12.43   & 9.47     \\ \cline{1-4}
Energy efficiency (MSa/s/W)       & 16.82    & 41.09    & 44.34    \\ \hline
\end{tabular}
\begin{tablenotes}\footnotesize
\item[a] Computed with the FLOPs per sample of Table~\ref{tab:complexity}.
\end{tablenotes}
\end{threeparttable}
}
\end{table}

DSP usage is determined by the number of non-trivial constant multiplications,
since trivial constants reduce to shifts and require no DSP slice. The MRU
nearly exhausts the DSP slices of the device, with its remaining multipliers
mapped to LUTs. The CRU needs approximately 18\% fewer DSP slices than the
MRU, a modest reduction because the multipliers that overflow the DSP slices
of the MRU are already implemented in LUTs. The refactorization of the CRU-R eliminates 336 multiplications per lane in the circulant stage. Together with the resulting changes in how the synthesis tool maps the remaining constant multiplications onto DSP slices and logic, this lowers DSP usage by approximately 44\% relative to the CRU and 54\% relative to the MRU.
Dynamic power follows the same trend: the CRU and CRU-R consume approximately
59\% and 62\% less than the MRU, and the CRU-R approximately 7\% less than the
CRU despite its higher LUT, FF and BRAM usage, which indicates that
multiplier arithmetic dominates the power.

The logic efficiency is defined as
\begin{equation}
\textnormal{GOP/s/kLUT}
=
\frac{\textnormal{FLOPs/sample}\times f_{\textnormal{s}}\times 10^{-9}}
{\textnormal{LUT}/1000},
\label{eq:gops}
\end{equation}
\noindent where the FLOPs per sample are taken from
Table~\ref{tab:complexity} and $f_{\textnormal{s}} = 611.9$~MSa/s is the sustained
sample rate. It measures the computation delivered per unit of FPGA logic. The CRU achieves the highest value, approximately 14\% above the MRU, because its LUT count decreases faster than its FLOPs. The CRU-R has the lowest value
since the refactorization reduces the FLOPs per sample while the LUT count
increases slightly; this metric therefore does not credit the saved
multiplications, which appear instead in the DSP usage and power.

The energy efficiency is the ratio of throughput to dynamic power,
\begin{equation}
\textnormal{MSa/s/W}
=
\frac{\textnormal{Throughput\,(MSa/s)}}{P\,(\textnormal{W})}.
\label{eq:msaw}
\end{equation}
Compared with the MRU, the CRU improves the energy efficiency by approximately
$2.4\times$ (41.09 against 16.82~MSa/s/W), and the CRU-R achieves the highest
value of all designs, approximately $2.6\times$ (44.34~MSa/s/W). These gains
are attributed to the reduced number of multiplications enabled by the
block-circulant structure and its refactorization.

\section{Conclusion}
This paper presented VORTEX, a framework of VLSI architectures for the efficient FPGA realization of recurrent units for PA linearization on resource-constrained platforms. The MRU decouples an input-adaptive update gate from retention at the computational cost of JANET, which makes it more robust to quantization and, after HW-exact fine-tuning, lets it outperform the existing designs in NMSE and ACPR at all but the shortest word length. The CRU employs a structured block-circulant input projection to reduce model size, FPGA resource utilization, and power consumption while trading part of the linearization accuracy for a much smaller parameter budget. Its refactored form, CRU-R, further reduces the multiplication cost; it starts from the trained CRU and is fine-tuned separately in fixed point. Experimental results in terms of NMSE, EVM, and ACPR, together with the implementation on the AMD RFSoC 4x2 board, show that the proposed units achieve improved performance--efficiency trade-offs compared with existing recurrent DPD designs~\cite{van2018unreasonable,fischer2025}. These results establish VORTEX as a practical framework for efficient recurrent DPD on FPGA-based and other resource-constrained platforms.

\bibliographystyle{IEEEtran}
\bibliography{ref}
\begin{IEEEbiography}
[{\includegraphics[width=1.07in,height=1.28in,clip,keepaspectratio]{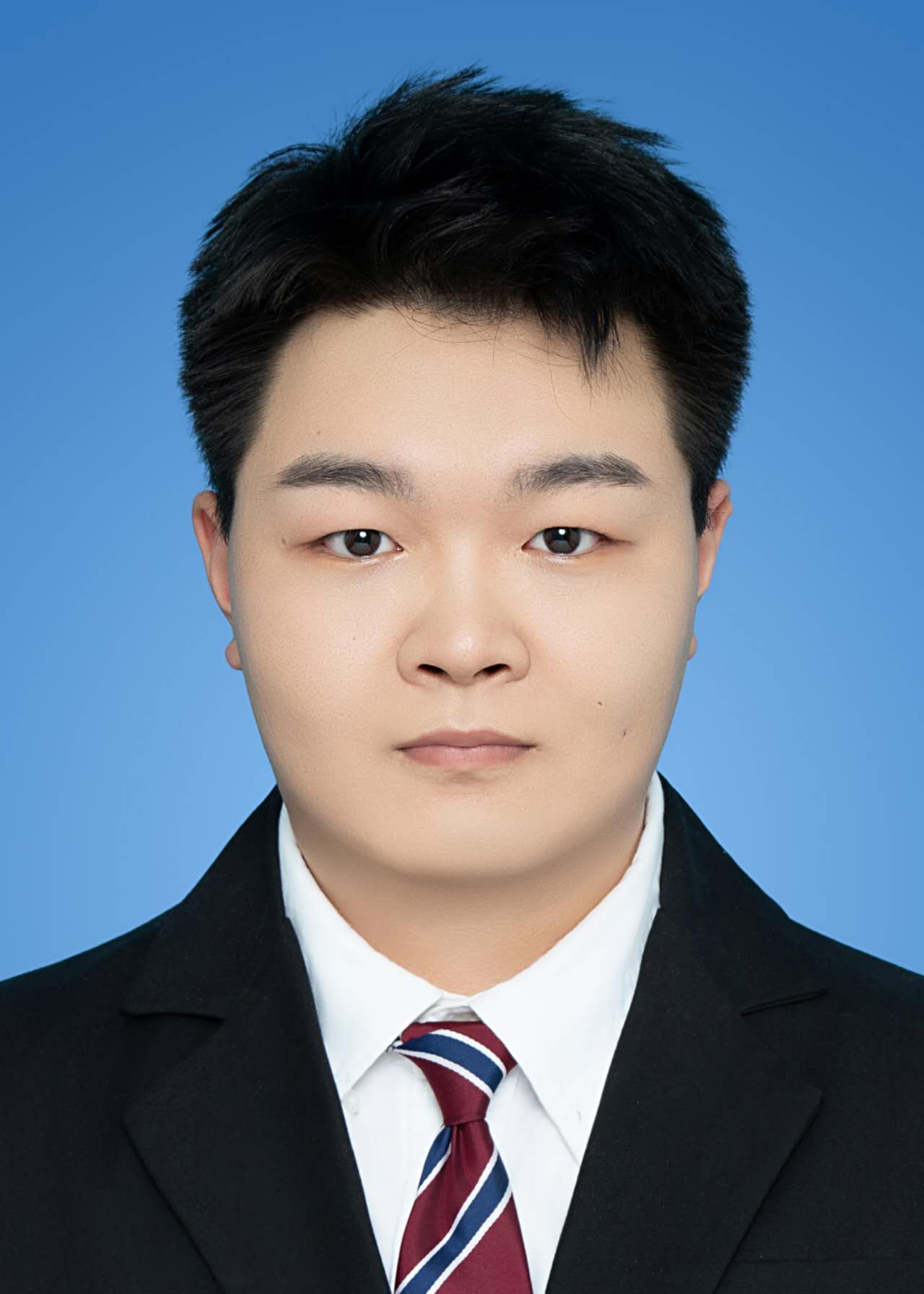}}]
{Xiaodong Liu} received his B.Eng. degree in Electronics from Xidian University, China and Heriot-Watt University, UK, in 2026, through a joint undergraduate program. He is currently pursuing the M.Phil. degree at The Chinese University of Hong Kong, Shenzhen, China, where he is investigating contactless palmprint acquisition and recognition. His broader research interests include biometric imaging, hand-based biometric systems, and the co-design of acquisition hardware and recognition algorithms.
\end{IEEEbiography}

\begin{IEEEbiography}
[{\includegraphics[width=1.07in,height=1.28in,clip,keepaspectratio]{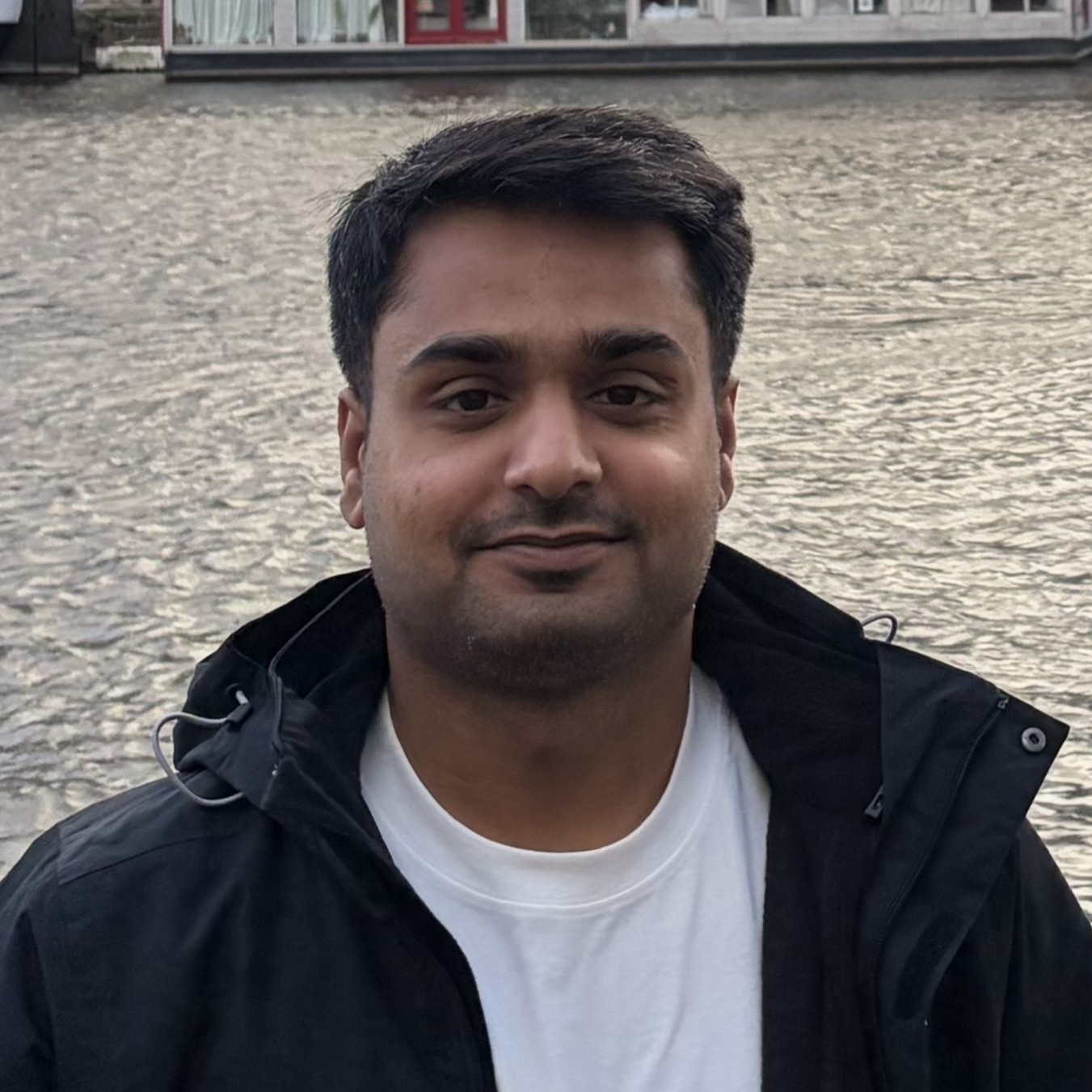}}]
{Anees Rehman} received his B.Sc. degree in Electrical (Electronics) Engineering from COMSATS University Islamabad, Abbottabad Campus, Pakistan, in 2023. In summer 2023, he was a research intern at the ECCoLe Lab, Institut National de la Recherche Scientifique (INRS), Montreal, Canada, working on machine learning hardware accelerators for wireless communications. From January 2024 to April 2025, he was an Associate Design Engineer at Xcelerium Inc., USA. He is currently pursuing a Ph.D. at Heriot-Watt University, Edinburgh, UK. His research focuses on machine learning-based techniques for mitigating power amplifier nonlinearities.
\end{IEEEbiography}

\begin{IEEEbiography}
[{\includegraphics[width=0.97in,height=1.18in,clip,keepaspectratio]{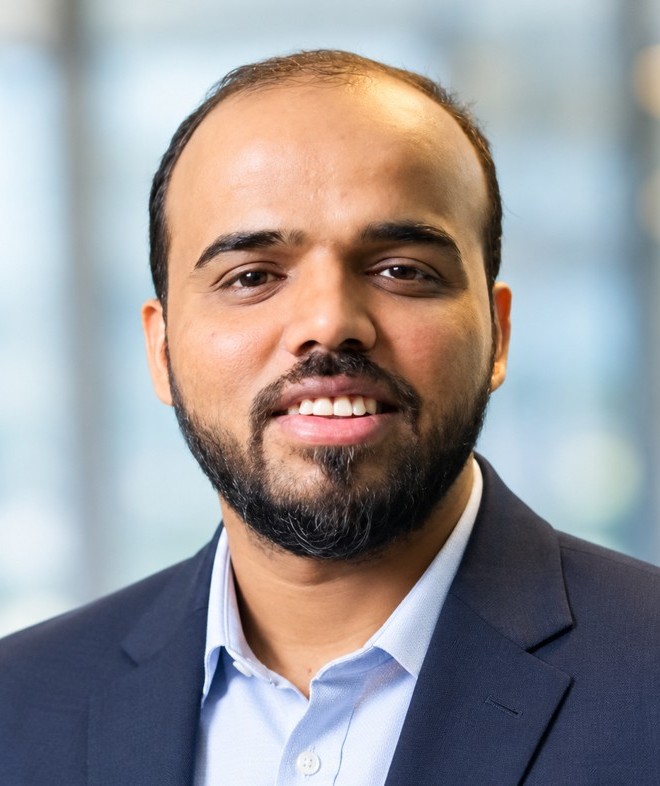}}]
{Mohd Tasleem Khan} (Senior Member, IEEE) received his B.Tech degree in Electronics in 2013 from AMU, India, and his Ph.D. in VLSI in 2019 from IIT Guwahati, India. He was a Principal Engineer at TSMC, Hsinchu, Taiwan, and has worked as an Assistant Professor in the Department of Electronics Engineering at IIT Dhanbad, India. He was a Postdoctoral Research Associate at Linköping University, Sweden, from 2021 to 2024. Currently, he is an Assistant Professor at Heriot-Watt University, Edinburgh, UK. His research and teaching interests include algorithms and architectures for VLSI implementation in Signal Processing, Machine Learning/AI, and Communication Systems. He is currently serving as an Associate Editor for IEEE Signal Processing Letters, IEEE Transactions on Neural Networks and Learning Systems; and IEEE Transactions on Automation Science and Engineering, and is part of the Editorial Board of IEEE Embedded Systems Letters. He is a member of the IEEE Signal Processing Society and the IEEE Circuits and Systems Society. He has served as a TPC member for IEEE ICJNN'25, ISVLSI'25, ICDCS'25.
\end{IEEEbiography}

\begin{IEEEbiography}
	[{\includegraphics[width=1.07in,height=1.28in,clip,keepaspectratio]{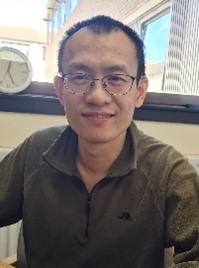}}]
	{Yuan Ding} (Member, IEEE) received the bachelor’s degree in electronic engineering from Beihang University, Beijing, China, in 2004, the master’s degree in electronic engineering from Tsinghua University, Beijing, in 2007, and the Ph.D. degree in electronic engineering from Queen’s University Belfast, Belfast, U.K., in 2014.
	He was a Radio Frequency (RF) Engineer with the Motorola Research and Development Centre, Beijing, from 2007 to 2009, before joining Freescale Semiconductor Inc., Beijing, as an RF Field Application Engineer, responsible for high-power base-station amplifier design, from 2009 to 2011. He is currently an Associate Professor with the Institute of Sensors, Signals and Systems, Heriot-Watt University, Edinburgh, U.K. His research interests are in the IoT-related physical-layer designs, antenna array, physical-layer security, massive active arrays, and other B5G related areas.
	Dr. Ding was the recipient of the IET Best Student Paper Award at LAPC 2013, the Young Scientists Awards in General Assembly and Scientific Symposium at the 2014 XXXIst URSI, Best Paper Award in International Conference on the UK-China Emerging Technologies (UCET), and the co-recipient of the Best Paper Award 2023 for his contributions in IEEE Proceedings.
\end{IEEEbiography}

\begin{IEEEbiography}
	[{\includegraphics[width=1.07in,height=1.28in,clip,keepaspectratio]{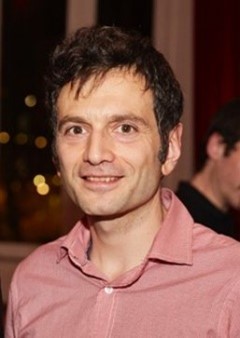}}]
	{George Goussetis} (IEEE Fellow) received the Diploma degree in Electrical and Computer Engineering from the National Technical University of Athens, Greece, in 1998, and the Ph.D. degree from the University of Westminster, London, UK, in 2002. In 2002 he also graduated B.Sc. in physics (first class) from University College London (UCL), UK. In 1998, he joined the Space Engineering, Rome, Italy, as RF Engineer and in 1999 the Wireless Communications Research Group, University of Westminster, UK, as a Research Assistant. Between 2002 and 2006 he was a Senior Research Fellow at Loughborough University, UK. He was Assistant Professor with Heriot-Watt University, Edinburgh, UK between 2006 and 2009 and Associate Professor with Queen’s University Belfast, UK, between 2009 and 2013. In 2013 he joined Heriot-Watt and was promoted to Professor in 2014. He is currently the director of the Institute of Sensors Signals and Systems at Heriot-Watt University. He has authored or co-authored over 500 peer-reviewed papers several book chapters one book and six patents. His research interests are in the area of microwave and antenna components and subsystems. 
	Dr. Goussetis held research fellowships from the Onassis foundation in 2001, the UK Royal Academy of Engineering between 2006-2011, and European Commission Marie-Curie in 2011-12 and again in 2014-17. He is the co-recipient of the 2011 European Space Agency young engineer of the year prize, the 2011 EuCAP best student paper prize, the 2012 EuCAP best antenna theory paper prize and the 2016 Bell Labs prize. He is the co-recipient of the Best Paper Award 2023 for his contributions in IEEE Proceedings. He served as Associate Editor to the IEEE Antennas and Wireless Propagation Letters between 2014-18.
\end{IEEEbiography}

\begin{IEEEbiography}[{\includegraphics[width=1in,height=1.25in,clip,keepaspectratio]{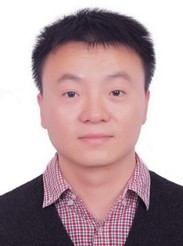}}]{Haijun Fan} (Member, IEEE) received the dual bachelor's degrees in Applied Physics and Communication Engineering from the University of Electronic Science and Technology of China, Chengdu, China, and the M.Sc. degree in Electromagnetic and Microwave Technology and the PhD degree in Electronic Science and Technology from Shanghai Jiao Tong University, Shanghai, China, in 2011 and 2016, respectively.
From 2016 to 2017, he was a Postdoctoral Fellow with the Department of Electronic Engineering, The Chinese University of Hong Kong, Hong Kong SAR, China. From 2018 to 2019, he was a Research Associate with the Institute of Sensors, Signals and Systems, Heriot-Watt University, Edinburgh, U.K. From 2019 to 2020, he was a Senior Power Amplifier Design Engineer with Ampleon, Nijmegen, The Netherlands. He is currently an Assistant Professor with the Institute of Sensors, Signals and Systems, Heriot-Watt University, Edinburgh, U.K.
His current research interests include RF and microwave power amplifiers, radio-frequency integrated circuits (RFICs), AI-driven design automation, and active antenna arrays. As the primary supervisor, he has mentored PhD students who received the Best Student Paper Award (Second Place) at the 2026 IEEE International Workshop on Antenna Technology (iWAT) and the Tom Brazil Fellowship Award (Second Place) at the 2026 European Microwave Week (EuMW).
\end{IEEEbiography}

\begin{IEEEbiography}[{\includegraphics[width=1in,height=1.25in,clip,keepaspectratio]{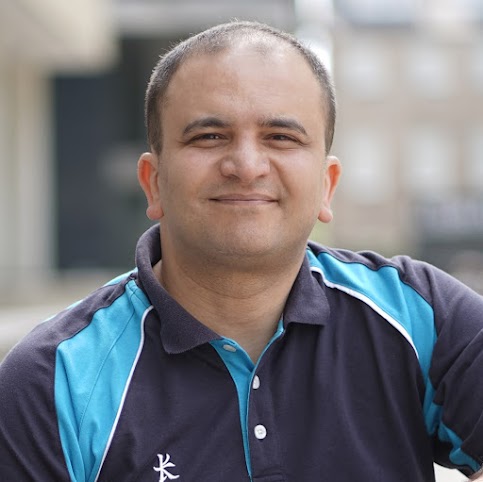}}]{Souheil Ben Smida} (Member, IEEE) received the M.Sc. degree in electronics and instrumentation from the University of Pierre and Marie Curie Paris 6, Paris, France, in 2000, and the Ph.D. degree in electronics and communications from the Ecole Nationale Suprieure des Telecommunications, Paris, in 2005. From 2006 to 2008, he was a Post-Doctoral Fellow with the iRadio Laboratory, University of Calgary, Calgary, AB, Canada. He was a Lecturer of electrical and electronic engineering with the University of Bristol, Bristol, U.K. He is currently an Associate Professor with Heriot-Watt University, Edinburgh, U.K. His current research interests include nonlinear characterization and linearization of power amplifiers for mobile and satellite applications and microwave instrumentation. 
\end{IEEEbiography}

\begin{IEEEbiography}[{\includegraphics[width=1in,height=1.25in,clip,keepaspectratio]{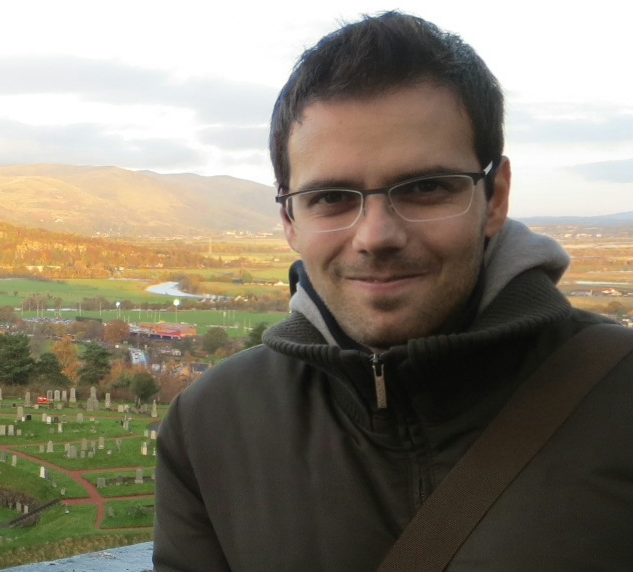}}]{João F. C. Mota}
	received the M.Sc. and Ph.D. degrees in electrical and computer engineering from the Technical University of Lisbon, Lisbon, Portugal, in 2008 and 2013, respectively, and the Ph.D. degree in electrical and computer engineering from Carnegie Mellon University, Pittsburgh, PA, USA, in 2013.
	He is currently an Assistant Professor of Signal and Image Processing with Heriot-Watt University, Edinburgh, U.K.
	His research interests include theoretical and practical aspects of high-dimensional data processing, inverse problems, optimization theory, machine learning, data science, and distributed information processing and control.
	Dr. Mota was a recipient of the 2015 IEEE Signal Processing Society Young Author Best Paper Award and is currently Associate Editor for IEEE Transactions on Signal Processing.
\end{IEEEbiography}
\vfill
\ifCLASSOPTIONcompsoc
\else
\fi
\ifCLASSOPTIONcaptionsoff
  \newpage
\fi
\end{document}